\documentclass[11pt]{article}
\usepackage[T1]{fontenc}
\usepackage{lmodern,microtype}
\usepackage[margin=1in]{geometry}
\usepackage{amsmath,amssymb,amsthm,mathtools}
\usepackage{enumitem,booktabs,array,xcolor}
\usepackage[colorlinks=true,linkcolor=blue!55!black,urlcolor=blue!55!black,citecolor=blue!55!black]{hyperref}
\hypersetup{pdftitle={Yet Another Proof that Reed--Muller Codes Achieve Capacity},pdfauthor={}}
\allowdisplaybreaks[1]
\numberwithin{equation}{section}
\newtheorem{theorem}{Theorem}[section]
\newtheorem{lemma}[theorem]{Lemma}

\newtheorem{corollary}[theorem]{Corollary}
\theoremstyle{definition}
\newtheorem{definition}[theorem]{Definition}
\newtheorem{example}[theorem]{Example}
\theoremstyle{remark}
\newtheorem{remark}[theorem]{Remark}
\newcommand{\E}{\mathbb E}
\newcommand{\Prb}{\mathbb P}
\newcommand{\F}{\mathbb F}
\newcommand{\cC}{\mathcal C}

\newcommand{\ind}{\mathbf 1}

\newcommand{\qe}{q_{\mathrm{eff}}}
\title{Yet Another Proof that Reed--Muller Codes Achieve Capacity}
\author{Henry D. Pfister\\[0.4em]
  \small Pierre R. Lamond Department of Electrical and Computer Engineering\\
  \small Department of Mathematics\\
  \small Duke Quantum Center\\
  \small Duke University, Durham, NC, USA}
\date{December 31, 2026}
\begin{document}
\maketitle

\begin{abstract}
A self-contained analysis is given for nested symmetric codes on binary memoryless symmetric channels.
For Reed--Muller (RM) codes, it establishes vanishing block-error probability up to capacity without using Fourier analysis, hypercontractivity, list decoding, or bounds on the weight enumerator.
Like previous work, the idea is to combine many weak estimates of a target bit.
The difference is better control of the dependence between these estimates.
Each estimate is defined by puncturing the code down to a subset of indices containing the target bit and computing the target's extrinsic probability given channel observations of all other bits in the subset.
Finner's inequality, which is an improved version of H\"older's inequality, then proves that combining all of these estimates results in a bit-error probability for the target that is much smaller than in previous approaches.
For RM codes, one can choose the subsets to be affine subspaces of the binary index space that contain the target coordinate.
In addition, this argument extends to camellia codes and to generalized Reed--Muller codes over non-binary fields on symmetric non-binary channels.
\end{abstract}

\section*{Executive summary}
\addcontentsline{toc}{section}{Executive summary}
\paragraph{What was known.}
Reed--Muller codes achieve capacity on the binary erasure channel
\cite{KudekarEtAl}. On every binary memoryless symmetric (BMS) channel,
their bit-error probability vanishes at all rates below capacity
\cite{ReevesPfister}, and so does their block-error probability
\cite{AbbeSandon}. The block-error proofs boost weak estimates of a bit through a recursive construction, together with Fourier estimates, hypercontractivity, bounds on the weight enumerator, and list decoding.

\paragraph{What is new.}
A single inequality replaces much of that machinery. For a binary linear code with a transitive symmetry group, consider a symmetric family of
projections (punctured codes) whose average rate is at most
\(R+\delta\). For each target, every other coordinate is used by at most
a fraction \(\rho\) of the projections through that target. On a BMS channel of
capacity \(C\), with \(\Delta=C-R-\delta>0\), the bit-error probability
is at most \(\exp[-\Delta/(2\rho)]\).
For Reed--Muller codes of length \(N=2^m\), uniform projections onto affine
subspaces of codimension \(t\) give \(\rho=(2^{m-t}-1)/(2^m-1)\), so
\(1/\rho\ge 2^t\). Taking \(t\) on the order of \(\delta\sqrt{\log N}\)
gives enough amplification for a union bound to establish vanishing
block error at every rate below capacity
(Theorem~\ref{thm:rm-intro}). The proof uses Finner's inequality, which is a generalization of H\"older's inequality.

\paragraph{Why it works.}
The gain comes from a better treatment of the independent noise across channel uses.
The projections
overlap heavily and their estimates are dependent, but Finner's
inequality combines all of them at once and charges each channel output
only for the fraction of projections that use it.

\paragraph{Why was it not found earlier?}
Earlier work on this question started by simplifying the problem in ways that broke the global symmetry. For example, the new analysis gives no gain for the two overlapping projections used in~\cite{ReevesPfister} nor for the sunflower of subspaces used in~\cite{AbbeSandon}.
The gain appears only when \(\rho\) is small and, for each target,
every other received value is only used by a small fraction of the projections.
Camellia codes~\cite{AbbeSandonCamellia} allow this but the connection wasn't made until now.

\paragraph{AI use.}
Before using any AI system on this problem, the author had tried to apply improvements of H\"{o}lder's inequality to the subspace sunflower. For the reason noted above, this did not work.
Finner's inequality is one such improvement, and what was missing was the full family of subspaces.
Later, the new approach was found when the author made significant use of GPT-6 to revisit the original proof for the binary symmetric channel in an attempt to extend the block-error result to the classical-quantum pure-state channel.
Ironically, the method does not extend directly to classical-quantum channels.
AI assistants were also used to help draft and revise this manuscript.

\tableofcontents
\clearpage

\section{Introduction}
\label{sec:roadmap}
Let \(J\) be a finite set of coordinates that is  totally ordered and define \(N=|J|\).
For a set \(\mathcal A\), we use \(\mathcal A^J\) to denote vectors indexed by $J$ with entries in $\mathcal{A}$. Let \(\cC\le\F_2^J\) denote a binary linear code
of length \(N\), dimension \(K\), and rate \(R\coloneqq K/N\). Let \(W\) denote a binary
memoryless symmetric (BMS) channel with output alphabet \(\mathcal Y\) and let \(C(W)\) denote its capacity in bits per channel use.
Let \(X\in\F_2^J\) be a uniform random codeword and let
\(Y\in\mathcal Y^J\) denote its observation through \(W\).

For $S\subseteq J$ and $i\in S$,
the channel outputs indexed by
\(S\setminus\{i\}\) induce an \emph{extrinsic estimate}
of \(X_i\), namely its conditional probability distribution given those
outputs. The index \(i\) is called the \emph{target coordinate}, and
\(X_i\) is the \emph{target bit}. The generic term \emph{target} is used when the distinction is clear from the context. The extrinsic estimate of the target does not use the channel output for the target. The
term \emph{extrinsic} comes from iterative decoding, where it describes
information about a symbol that comes only from the other symbols.
If \(X_i\) can be recovered weakly, for example with error probability
less than \(1/2\), from many different extrinsic estimates, then it
can sometimes be recovered with much smaller error probability. This
happens when no single channel output is used by too large a fraction of the
estimates, even though the estimates are far from independent.

Puncturing the code down to the coordinates in a subset \(S\) gives a
shorter code \(\cC|_S\coloneqq\{c_S:c\in\cC\}\). Mathematically, puncturing a code down to \(S\) is perhaps better described as projecting every codeword onto the coordinates in \(S\),
and this language is more convenient once many subsets are in
play. Each coordinate subset \(S\) defines a \emph{projected code}
\(\cC|_S\), and we also refer to \(S\), and to the extrinsic estimate it
provides, as a \emph{projection}. Since \(X_S\) is uniform on \(\cC|_S\)
(Section~\ref{sec:coding}), the extrinsic estimate from \(S\) is what
a decoder for the short code would compute about \(X_i\) from its other
outputs. The proof combines these shorter-code estimates from many different subsets.

\subsection{Overview of main result}
The analysis assigns a probability mass \(\alpha(S)\) to each
projection \(S\) of a fixed size \(M\).
Two numerical quantities control our analysis of decoding:
\begin{enumerate}[leftmargin=*]
 \item The average rate \(R'\) of the projected codes under \(\alpha\).
 We want \(R'\le R+\delta\), where \(\delta\ge0\) is a tolerable rate
 increase.
 \item The largest probability \(\rho\) that another coordinate is
 retained in a randomly chosen projection through the target. If  \(\rho\) is small, then the projections don't use any coordinate too often.
 
\end{enumerate}
Each projection through the target retains \(M-1\) of the \(N-1\)
other coordinates. If these coordinates all have the same load, the
maximum load is exactly \(\rho=(M-1)/(N-1)\). In general, this ratio is
a lower bound on the maximum load (Lemma~\ref{lem:loads}). Smaller
projections reduce the load under exact balance, while keeping their
rates close to \(R\) requires them to retain enough of the code structure.

There is also a subtle structural requirement: the target must be no worse than
a typical position of the projected codes. This holds when all
coordinates of the code are equivalent under its symmetries and \(\alpha\)
respects those symmetries (Lemma~\ref{lem:seed}).

The projection families we use are closely related to the camellia codes of Abbe and Sandon~\cite{AbbeSandonCamellia}.
This approach uses many
projections whose overlaps are spread across the coordinates. When the
average projected rate stays a fixed amount below capacity, the bounds
below give exponential decay in \(1/\rho\), which can allow a union
bound over all bits to control the block-error probability.
For RM codes, we use petals from the same family of affine-flat restrictions as in their construction~\cite[Lemma~4]{AbbeSandonCamellia}.

Under those assumptions, which are stated precisely in Definition~\ref{def:standing}, we define
\[
 \Delta\coloneqq C(W)-R-\delta>0.
\]
Then, the main bounds, which are proved in Theorems~\ref{thm:bec}
and~\ref{thm:bms}, are given by
\begin{align}
 P_e(i)&\le \exp(-\Delta/\rho)
 &&\text{on the binary erasure channel},\label{eq:preview-bec}\\
 P_b(i)&\le \exp[-\Delta/(2\rho)]
 &&\text{on a BMS channel}.\label{eq:preview-bms}
\end{align}
Here \(P_e(i)\) is the probability of an extrinsic decoding erasure where
the target bit remains ambiguous. The quantity \(P_b(i)\) is the
probability of an incorrect bit decision. Both exclude the target's
own channel output. They are defined in Definitions~\ref{def:errors}
and~\ref{def:ambiguity}.

Let \(\mathrm{RM}(r,m)\) denote the Reed--Muller code of order \(r\) and
length \(N=2^m\) as defined in Section~\ref{sec:capacity}.
We choose uniformly among affine subspaces of codimension \(t\). Each
has \(M=2^{m-t}\) points, so exact balance gives
\(\rho=(2^{m-t}-1)/(2^m-1) \leq 2^{-t}\). The proof of the theorem chooses \(t\) to
balance this load against the increase in the projected rate.

\begin{theorem}[Reed--Muller codes achieve capacity]
\label{thm:rm-intro}
For a BMS channel $W$ and a sequence of \(\mathrm{RM}(r_m,m)\) codes defined by $r_m \in [m]$, let $\gamma_m =  C(W) - R_m$. Then, for every \(m\ge1\), the block-error
probability of \(\mathrm{RM}(r_m,m)\) on \(W\) under optimal decoding
satisfies
\[
 P_{\mathrm{block}}
 \le\exp\left(m\ln2-\frac{2^{\gamma_m \sqrt{3m/2}-5}}{\sqrt{m}}\right).
\]
For any fixed \(0<R<C(W)\), one can choose an order sequence $r_m$ whose rates converge to \(R\). In that case, $\gamma_m$  converges to \(C(W)-R>0\) and the negative term dominates so that \(P_{\mathrm{block}}\to0\).
\end{theorem}

The proof has three parts. A chain-rule calculation for mutual
information in Section~\ref{sec:seed} shows that, if the projected
codes have rates below capacity, then their channel outputs carry
extrinsic information about the target bit on average.
This plays the role of the EXIT area bound in~\cite{ReevesPfisterGRM,PfisterReeves} but uses the simplified argument from~\cite{AbbeSandon}.
Next, Finner's inequality in Section~\ref{sec:finner} is used to bound the
expectation of a product of functions on overlapping
sets of independent variables by a product of their separate
expectations with exponents that charge each variable only for the
fraction of functions that use it. Section~\ref{sec:subsets} turns a
family of projections into such exponents. Lastly, the inequality is
applied to the channel noise, which is independent across coordinates.
For the
erasure channel in Section~\ref{sec:bec}, the functions are indicators that a projection leaves
the target ambiguous. For a general BMS channel in Section~\ref{sec:bms}, they are likelihood
ratios and the argument is essentially a Chernoff bound. Comparing the result with
the average information from the first part bounds the failure
probability.

\paragraph{A guide for readers.}
The text is written to be self-contained for a general audience.
Readers who know coding theory can skip the background in
Sections~\ref{sec:codes-bg} to~\ref{sec:extrinsic}
and~\ref{sec:rm-def}, after a look at
Definition~\ref{def:extrinsic} for the notation. For them, the argument
is contained in Theorem~\ref{thm:finner}, the two lemmas of
Section~\ref{sec:seed}, Definition~\ref{def:standing}, the proofs of
Theorems~\ref{thm:bec} and~\ref{thm:bms}, and
Section~\ref{sec:rm-proof}.

\subsection{Historical notes}
Reed--Muller codes were shown to achieve capacity on the binary erasure
channel by Kudekar et al.~\cite{KudekarEtAl}. On BMS channels, Reeves
and Pfister~\cite{ReevesPfister} proved vanishing bit-error probability
at all rates below capacity, and Abbe and Sandon~\cite{AbbeSandon}
proved vanishing block-error probability. Nonbinary results under
specified channel symmetries appear in Reeves and
Pfister~\cite{ReevesPfisterGRM} and extensions based on symmetry and nesting can be found in~\cite{PfisterReeves}. The strategy used here, boosting many weak
estimates of a bit obtained from subspaces through its coordinate,
can be seen as an improvement of the camellia boosting argument of Abbe and
Sandon~\cite{AbbeSandonCamellia}.

The possibility of such an improvement was anticipated by~\cite[Remark 17]{PfisterReeves} which noted that strengthening the dependence bound for subspace sunflower estimates might obtain a direct proof of vanishing block-error probability without weight-enumerator bounds. Theorem~\ref{thm:rm-intro} achieves this goal but uses all affine flats of a fixed codimension rather than the subspace sunflower.

Finner's inequality~\cite{Finner} is stated in Theorem~\ref{thm:finner} and used to control the correlation due to  overlaps.
The result is a bit-error probability bound strong enough for a union bound over all bits in the block.
Section~\ref{sec:related} and
Appendix~\ref{app:finner} describe its proof, history, and connections.

A separate line of work studies how sharply the block-error probability of Reed--Muller codes transitions from zero to one as the channel degrades.
For fixed rates on the binary erasure and binary symmetric channels, Hassani et al.~\cite{HassaniEtAlWidth} used bounds on the weight enumerator to show that the width of this transition is \(O(N^{-1/2+\kappa})\) for any \(\kappa>0\), which is nearly optimal. Their argument does not determine the location of the transition with the same precision because the block-error probability is not governed by the area theorem.
For the binary erasure channel, a new approach to this scaling analysis recently resolved this by analyzing the bit-error probability transition directly and showing that the gap to capacity at a fixed block-error probability is \(N^{-1/2+o(1)}\)~\cite{HassaniEtAlBEC}.

\subsection{Notation}
The terms \emph{target}, \emph{projection}, \emph{projected code}, and
\emph{extrinsic estimate} are used as defined at the start of this
section, and a \emph{channel output} always means a single
\(Y_j\in\mathcal Y\).
Let $[m]\coloneqq \{1,2,\ldots,m\}$ denote initial sets of natural numbers.
For a vector $y\in \mathcal{A}^J$, let \(\operatorname{supp}(y)\coloneqq\{j\in J :y_j\ne0\}\) denote its support.
A glossary of the main symbols can be found in Table~\ref{tab:notation}.

We assume background in probability and information theory at the level of the first
chapters of Cover and Thomas~\cite{CoverThomas}, with the following
conventions.

\emph{Distributions.} The distribution of a random variable is specified by a probability
mass function (pmf) if discrete, or a probability density function (pdf) if continuous.
For a random variable $U$, these are both denoted by
\(p_U\).  For a distribution \(\mu\) and a set
\(A\) of outcomes, \(\mu(A)\) is the probability of \(A\). Channel
outputs may be continuous and, in that case, the implied densities always exist with respect to a common dominating measure and the displayed integrals exist but may be infinite.

\emph{Subscripts.} A subscript on an expectation, probability, or
entropy, as in \(\E_{\alpha_i}\), \(\Prb_{\alpha}\), or \(H_Q\),
names the distribution used. For example, \(\E_{\alpha_i}[I_i(S)]=\sum_S\alpha_i(S)I_i(S)\) where \(I_i(S)\) is a real number for each $S\subseteq J$ and $i \in S$.

\emph{Information quantities.} Logarithms are base two unless \(\ln\)
is written, so information is measured in bits. The binary entropy
function is \(h_2(u)\coloneqq-u\log_2u-(1-u)\log_2(1-u)\). The relative
entropy between pmfs on the same alphabet is
\[
 D(p_U\Vert r_U)\coloneqq\sum_up_U(u)\log_2\frac{p_U(u)}{r_U(u)},
\]
with an integral in place of the sum for densities. Here
\(0\log_2(0/r)=0\), and the value is \(+\infty\) if \(p_U\) gives
positive probability where \(r_U\) is zero. Mutual information is
\(I(U;V)\coloneqq D(p_{U,V}\Vert p_Up_V)\), and conditional mutual
information \(I(U;V\mid T)\) is the average over \(T\) of the same
quantity for the conditional distributions given \(T\). For a bit \(U\)
and a possibly continuous \(V\), the conditional entropy
\(H(U\mid V)\coloneqq\E[h_2(p_{U\mid V}(0))]\) is the average binary
entropy of the posterior, and \(I(U;V)=H(U)-H(U\mid V)\). 

\begin{table}[tbp]
\centering
\caption{Main symbols and their meanings.}
\label{tab:notation}
\small
\begin{tabular}{@{}ll@{}}
\toprule
\(J\) & totally ordered coordinate set\\
\(N,\ K,\ R\) & length, dimension, and rate of the code \(\cC\)\\
\(W,\ C(W)\) & channel and its capacity\\
\(X,\ Y\) & uniform codeword and its channel outputs\\
\(i\) & target coordinate\\
\(S,\ M\) & projection and its size\\
\(\cC|_S,\ K_S,\ R(S)\) & projected code, its dimension and rate\\
\(\Phi_i^S (y_{S\setminus\{i\}})\) & extrinsic posterior map
              \(y\mapsto \Prb\{X_i=1\mid Y_{S\setminus\{i\}}=y_{S\setminus\{i\}}\}\)\\
\(I_i(S),\ h_i(S)\) & \(I(X_i;Y_{S\setminus\{i\}})\) and \(H(X_i\mid Y_{S\setminus\{i\}})\)\\
\(\alpha,\ \alpha_i\) & projection distribution on \(M\)-subsets and \(\alpha\) conditioned
              on containing \(i\)\\
\(\pi_i\) & probability under \(\alpha\) that a projection contains \(i\)\\
\(R',\ \delta,\ \Delta\) & average projected rate, rate allowance,
              and gap \(C(W)-R-\delta\)\\
\(\lambda_i(j),\ \rho,\ \qe\) & load of coordinate \(j\), maximum load,
              and \(1/\rho\)\\
\(w_i(S)\) & weight \(\alpha_i(S)/\rho\) of a projection\\
\(V,\ \mu\) & independent channel noise variables and their
              product distribution\\
\(\mathcal B,\ w_B\) & collection of coordinate subsets and its weights
              in Finner's inequality\\
\(\nu,\ \nu_B\) & joint erasure-pattern law and its marginal on \(B\)\\
\(P_e(i),\ P_b(i)\) & extrinsic erasure and bit-error probabilities\\
\(Z_{S,i}\) & Bhattacharyya parameter for projection \(S\) and target \(i\)\\
\bottomrule
\end{tabular}
\end{table}

\section{Codes, channels, and combining extrinsic estimates}
\label{sec:coding}

\subsection{Binary linear codes and puncturing}
\label{sec:codes-bg}
Let \(\F_2\coloneqq\{0,1\}\) be the finite field with two elements where addition and multiplication are applied modulo two. A binary linear code \(\cC\le\F_2^J\) is a vector subspace.
If its dimension is \(K\), it has \(2^K\) words, and its rate is \(K/N\).
A uniform codeword \(X\) has distribution
\[
 p_X(x)\coloneqq
 \begin{cases}2^{-K},&x\in\cC,\\0,&x\notin\cC.\end{cases}
\]
We assume that for each coordinate there is a codeword with a one in that coordinate.
Since the zero word belongs to the code, this
means both bit values occur. Adding any word with a one at position
\(j\) pairs words with \(x_j=0\) and \(x_j=1\). Therefore every
\(X_j\) is uniform and \(H(X_j)=1\).

Puncturing deletes selected coordinate positions from every codeword.
For \(S\subseteq J\), the subvector \(c_S=(c_j)_{j\in S}\) is indexed
by \(S\) and written in the order that \(S\) inherits from \(J\).
Projecting every codeword onto \(S\) gives the projected code
\[
 \cC|_S\coloneqq\{c_S:c\in\cC\}\subseteq\F_2^S.
\]
Next, we define
\(K_S\coloneqq\dim(\cC|_S)\) which, for \(|S|=M\), allows us to write the code rate of $\cC|_S$ as
\[
 R(S)\coloneqq K_S/M.
\]

A uniform full codeword projects uniformly onto \(\cC|_S\).
Indeed, the projection \(c\mapsto c_S\) is a linear map from \(\cC\)
onto \(\cC|_S\), so each projected word has the same number
\(2^{K-K_S}\) of preimages and therefore has probability
\(2^{K-K_S}/2^K=2^{-K_S}\).

\subsection{A memoryless channel and its joint distribution}
A binary-input channel \(W\) is specified by conditional mass functions
or densities \(W(y\mid x)\), \(x\in\{0,1\}\). Each sums or integrates
to one. Memoryless use of the channel means that, conditional on a
fixed word \(x \in \{0,1\}^J\), we have
\[
 p_{Y\mid X=x}(y)=\prod_{j\in J} W(y_j\mid x_j).
\]
Together with \(p_X\), this defines the communication model:
\begin{equation}
 p_{X,Y}(x,y)\coloneqq p_X(x)\prod_{j\in J} W(y_j\mid x_j).
 \label{eq:communication-law}
\end{equation}
The outputs are independent conditional on the entire word \(X=x\).
Without conditioning on \(X\), dependencies between codeword
coordinates can induce dependencies between channel outputs.

For a single channel use with input distribution \(p_U\), the joint
distribution is \(p_{U,V}(u,v)=p_U(u)W(v\mid u)\).
The channel capacity is \(C(W)\coloneqq\max_{p_U}I(U;V)\), where this
maximization ranges over input distributions for that single use.
We sometimes use the shorthand \(C\) when the channel is clear from
the context.

A binary memoryless symmetric channel, abbreviated BMS, has an
invertible relabeling \(\tau \colon \mathcal{Y} \to \mathcal{Y}\) of its output alphabet that exchanges the
two input-conditional output distributions and satisfies \(\tau(\tau(y))=y\).  For a discrete channel, \(\tau\) is a permutation.
For a continuous output, the vector of observed log-likelihood ratios is sufficient for decoding~\cite[Lemma~4.7]{RichardsonUrbanke}. In this representation the channel symmetry $\tau(y)=-y$ acts by negating each affected log-likelihood ratio.

Standard examples are the binary symmetric channel (BSC), which flips an input
bit with probability \(\varepsilon\), and the binary erasure channel
(BEC), which replaces it by an erasure symbol with probability
\(\varepsilon\). Additionally, the binary-input additive white Gaussian noise channel is a continuous example that typically uses antipodal $\pm 1$ input values with zero-mean additive Gaussian noise, where the noise variance determines the channel quality.
 Symmetry implies that a uniform input distribution
achieves capacity~\cite{CoverThomas}.
Thus every coordinate in \eqref{eq:communication-law} satisfies \(I(X_j;Y_j)=C(W)\).

\subsection{Extrinsic estimates and their information}
\label{sec:extrinsic}

Fix a target \(i\). An extrinsic decoder estimates \(X_i\) using
\(Y_{J\setminus\{i\}}\), without using \(Y_i\).

\begin{definition}[Extrinsic estimate]
\label{def:extrinsic}
For \(i\in S\subseteq J\), let
\(Y_{S\setminus\{i\}}\coloneqq(Y_j)_{j\in S\setminus\{i\}}\) and define
the function
\begin{equation}
 \Phi_i^S(y_{S\setminus\{i\}})\coloneqq
 \Prb\{X_i=1\mid Y_{S\setminus\{i\}}=y_{S\setminus\{i\}}\}.
 \label{eq:Phi}
\end{equation}
The \emph{extrinsic estimate} of \(X_i\) from \(S\) is the random
variable \(\Phi_i^S(Y_{S\setminus\{i\}})\). Its \emph{extrinsic
information} and \emph{extrinsic entropy} are the numbers
\begin{equation}
 I_i(S)\coloneqq I(X_i;Y_{S\setminus\{i\}}),\qquad
 h_i(S)\coloneqq H(X_i\mid Y_{S\setminus\{i\}})=1-I_i(S).
 \label{eq:local-info}
\end{equation}
\end{definition}

Since \(X_i\) is a bit, the value \(\Phi_i^S (y_{S\setminus\{i\}})\) determines its
conditional distribution given the outputs in \(S\setminus\{i\}\).
The lowercase \(h\) is a reminder that this conditional entropy is the
average binary entropy of the extrinsic estimate:
\begin{equation}
 h_i(S)=\E\bigl[h_2\bigl(\Phi_i^S(Y_{S\setminus\{i\}})\bigr)\bigr].
 \label{eq:h-Phi}
\end{equation}
The joint distribution of $X_i,Y_{S\setminus\{i\}}$ is a marginal of \eqref{eq:communication-law}. Equivalently, one may start with a
uniform word of \(\cC|_S\), by the puncturing calculation above, and both
models give the same extrinsic estimate.

\begin{definition}[Extrinsic error probabilities]
\label{def:errors}
The \emph{extrinsic bit-error probability} \(P_b(i)\) is the average
probability of a wrong decision by the maximum-a-posteriori (MAP)
decoder, which selects the more likely value of \(X_i\) given
\(Y_{J\setminus\{i\}}\) and uses an independent fair coin for equal
posterior probabilities. On a BEC, the \emph{extrinsic erasure
probability} \(P_e(i)\) is the probability that both values of \(X_i\)
remain compatible with the unerased channel outputs in
\(Y_{J\setminus\{i\}}\).
\end{definition}

Section~\ref{sec:bec} restates \(P_e(i)\) in terms of erasure patterns
and then relates the two.

\subsection{Combining many extrinsic estimates}
\label{sec:finner}
Every set \(S\) through the target defines an extrinsic estimate,
and a decoder is free to use all of them.
For a fixed transmitted codeword, estimates based on disjoint output sets are independent because they are functions of disjoint groups of independent channel uses.
In this case, the expectation of products of estimates equals the product of their expectations.
With estimates based on overlapping sets, this does not hold in general.
But, one can still use Finner's inequality to bound the expectation of products of estimates in terms of products of their expectations~\cite{Finner}. One only requires independence of the underlying variables (e.g.,  the channel noise) and not of the functions computed from them.

As before, \(J\) is a finite coordinate set that is totally ordered. At coordinate
\(j\in J\), let \(\mu_j\) be a distribution over the outcome set
\(\mathcal V_j\). On the Cartesian product
\(\mathcal V=\prod_{j\in J}\mathcal V_j\), define
\[
 \mu(v)\coloneqq\prod_{j\in J}\mu_j(v_j).
\]
Thus the coordinates of \(V\coloneqq(V_j)_{j\in J}\) are independent
under \(\mu\). For \(B\subseteq J\), write \(v_B\coloneqq(v_j)_{j\in B}\),
and let \(\mu_B\coloneqq\prod_{j\in B}\mu_j\) be the distribution of
\(V_B\). Let \(\mathcal B\) be a finite collection of subsets of \(J\),
which may overlap.

\begin{definition}[Fractional matching]
\label{def:matching}
Weights \(w_B>0\), \(B\in\mathcal B\), form a \emph{fractional
matching} of \(J\) if
\begin{equation}
 \sum_{B\in\mathcal B:\, j\in B}w_B\le1
 \qquad(j\in J).
 \label{eq:fractional-matching}
\end{equation}
\end{definition}

One may think of each coordinate as having one unit of budget, shared
among all sets that use it.

\begin{theorem}[Finner's inequality]
\label{thm:finner}
Let \(\mu\) be a product distribution and let the weights \(w_B>0\)
form a fractional matching (Definition~\ref{def:matching}). For nonnegative functions
\(f_B\) of \(v_B\) with finite expectations,
\begin{equation}
 \E_{\mu}\left[\prod_{B\in\mathcal B}f_B(V_B)^{w_B}\right]
 \le\prod_{B\in\mathcal B}
       \left(\E_{\mu_B}[f_B(V_B)]\right)^{w_B}.
 \label{eq:finner}
\end{equation}
\end{theorem}

This is Finner's generalization of H\"older's
inequality~\cite{Finner}, stated for probability distributions.
A number of proofs are known (e.g., the original combines H\"{o}lder's inequality with an induction on the number of variables~\cite{Finner}) and Appendix~\ref{app:finner} gives an information-theoretic proof that uses only the chain rule and convexity of relative entropy. Two special cases are
familiar. For disjoint sets with unit weights, \eqref{eq:finner} is the
product rule for independent variables, with equality. If the functions all depend on the same coordinates and the weights sum to one, then this equals H\"older's inequality. In between, the weights
measure the cost of overlap: a function whose variables are shared with
other functions contributes a fractional power of its
expectation.

The simplest application is to events.

\begin{corollary}[Events that all occur]
\label{lem:event}
Let \(\mu\) be a product distribution and let the weights \(w_B>0\)
form a fractional matching (Definition~\ref{def:matching}). Let \(F\subseteq\mathcal V\) be
the event and suppose that, for all \(B\in\mathcal B\), an event
\(A_B\subseteq\prod_{j\in B}\mathcal V_j\) satisfies
\(F\subseteq\{v:v_B\in A_B\}\) (i.e., the joint event $F$ implies all local events $A_B$). Then, with \(p_B\coloneqq\mu_B(A_B)\), we have
\begin{equation}
 \mu(F)\le\prod_{B\in\mathcal B}p_B^{w_B}.
 \label{eq:event-amplification}
\end{equation}
\end{corollary}
\begin{proof}
Let \(f_B\) be the indicator function of \(A_B\). Every \(f_B(v_B)\)
equals one when \(v\in F\), so
\(\ind\{v\in F\}\le\prod_Bf_B(v_B)^{w_B}\). Take expectations
under \(\mu\) and apply Theorem~\ref{thm:finner}.
\end{proof}

\subsection{Related inequalities}
\label{sec:related}
Theorem~\ref{thm:finner} belongs to a family of inequalities that bound
a quantity on a product space by quantities on its coordinate
projections. An early version is the Loomis--Whitney
inequality~\cite{LoomisWhitney}: for $n\geq 2$, a finite set
\(A\subseteq\mathbb Z^n\) satisfies
\(|A|^{n-1}\le\prod_{j=1}^n|\pi_j(A)|\), where \(\pi_j\) deletes
coordinate \(j\). After normalization, this is \eqref{eq:finner} for
indicator functions, the \(n\) sets \(B=J\setminus\{j\}\), and weights
\(1/(n-1)\). Brascamp--Lieb inequalities~\cite{BrascampLieb} replace
coordinate projections by general linear maps and probability
distributions by Lebesgue measure. In that family, \eqref{eq:finner} is
the coordinate-projection case on a product probability space.
Inequalities of this kind have equivalent formulations in terms of
entropy. Appendix~\ref{app:finner} uses such a formulation to prove
Theorem~\ref{thm:finner} and provides further references.

\subsection{A first example: \texorpdfstring{\(\mathrm{RM}(1,3)\)}{RM(1,3)} on the erasure channel}
\label{sec:rm13}
On the \(\operatorname{BEC}(\varepsilon)\), let \(E_j\in\{0,1\}\) indicate
that the output at coordinate \(j\) is erased. The indicators \(E_j\)
are independent of one another and of the transmitted codeword, and satisfy \(\Prb\{E_j=1\}=\varepsilon\).
Let \(\nu\) be their joint law and \(\nu_B\) its marginal on
the coordinates in \(B\subseteq J\).
For decoding, the independent variables of Theorem~\ref{thm:finner} are the erasure indicators, the set \(B\) is the output set \(S\setminus\{i\}\) of a projection, and \(F_i\) is the event that the optimal decoder fails to recover bit $i$ with certainty from the full extrinsic output.
On the erasure channel, whenever \(F_i\) occurs, each projection also fails to  recover that bit with certainty, so Corollary~\ref{lem:event} applies.

Take \(J=\F_2^3\) in lexicographic order with \(0<1\). The code
\(\mathrm{RM}(1,3)\) consists of the evaluations of
\[
 f(x_1,x_2,x_3)=a_0+a_1x_1+a_2x_2+a_3x_3,
 \qquad (a_0,a_1,a_2,a_3)\in\F_2^4.
\]
Its dimension is four and its rate is \(1/2\). Choose target \(i=000\).
We call the target \emph{ambiguous} if two codewords agree at every
unerased coordinate other than the target but differ at the target.
Let the ambiguity event \(F_i\) be the set of erasure patterns on the seven nonzero points
for which this happens. Then \(P_e(i)=\nu_{J\setminus\{i\}}(F_i)\).

For projections, use the seven two-dimensional subspaces of \(\F_2^3\),
which are planes through \(000\). Their nonzero points are
\[
\begin{array}{lll}
 \{001,010,011\},&\{001,100,101\},&\{001,110,111\},\\
 \{010,100,110\},&\{010,101,111\},&\{011,100,111\},\\
 \{011,101,110\}.&&
\end{array}
\]
These triples are the sets \(S\setminus\{i\}\). Each nonzero point occurs in three
of them. Give every plane the weight \(1/3\). Then every nonzero point
carries total weight exactly one, so \eqref{eq:fractional-matching}
holds, and the weights sum to \(7/3\).

Each projected code equals  \(\mathrm{RM}(1,2)\), which is the
length-four even-parity code whose four symbols sum to zero. So, the other bits determine the target bit only if all three other bits are not erased.
Thus, each projection fails to recover the target  with probability
\[
 p=1-(1-\varepsilon)^3.
\]
If two codewords make the target bit ambiguous for the full code, their
restrictions to any plane make it ambiguous for that plane. So \(F_i\) is
contained in the failure event of every plane, and
Corollary~\ref{lem:event} gives
\begin{equation}
 P_e(000)
       \le\bigl(1-(1-\varepsilon)^3\bigr)^{7/3}=p^{7/3}.
 \label{eq:rm13-bound}
\end{equation}
The corollary applies because the erasure indicators are independent.
The seven ambiguity events are dependent, since the planes share
points, and the exponent \(7/3\) is the price of that sharing.
For example, \(\varepsilon=0.1\) gives \(p=0.271\) and the bound is
approximately \(0.04753\). Enumerating the \(2^7\) erasure patterns
gives the exact value \(P_e(000)\approx0.00681\). Treating the seven
planes as independent would suggest \(p^7\approx1.1\times10^{-4}\),
which is smaller than the exact value and thus not a valid bound.

The general argument follows the same steps, and each step raises a
question that the next sections answer.
\begin{enumerate}[leftmargin=*]
 \item \emph{Which weights?} Here every point lies in the same number
 of planes, and equal weights were the obvious choice.
 Section~\ref{sec:subsets} builds weights for a general family of
 projections and shows that the exponent is controlled by the most
 heavily used coordinate.
 \item \emph{Why is a projection informative?} Here \(p\) was computed
 by hand. Section~\ref{sec:seed} shows that, for a symmetric family,
 the projections are informative on average whenever their codes have
 rate below capacity.
 \item \emph{What replaces the events on a noisy channel?} There,
 failure of the full decoder does not force failure of every
 projection, and the channel outputs are not independent.
 Section~\ref{sec:bms} applies Theorem~\ref{thm:finner} to likelihood
 ratios, with the noise distribution of the all-zero codeword as the
 product distribution.
\end{enumerate}

\section{Weights from a probability distribution on projections}
\label{sec:subsets}
Theorem~\ref{thm:finner} asks for weights on the output sets \(S\setminus\{i\}\)
that form a fractional matching. In the example of
Section~\ref{sec:rm13} equal weights worked. This section constructs
the weights for a general family of projections.
It is convenient to encode the weights as a probability distribution
\(\alpha\) on coordinate subsets. Nothing is sampled: the decoder
constructed later uses every subset of positive weight, and all weights
are chosen before observing channel outputs. For Reed--Muller codes,
\(\alpha\) will be uniform on the affine subspaces of a fixed dimension.

\subsection{Distributions on projections}
\begin{definition}[Projection distribution]
\label{def:projection-distribution}
Fix an integer \(2\le M\le N\), and let
\[
 \Omega\coloneqq\binom{J}{M}=\{S\subseteq J:|S|=M\}.
\]
A \emph{projection distribution} is a probability mass function \(\alpha\)
on \(\Omega\), with masses \(\alpha(S)\). For a target \(i\), let
\(\Omega_i\coloneqq\{S\in\Omega:i\in S\}\) and
\[
 \pi_i\coloneqq\Prb_{\alpha}\{i\in S\}
      =\sum_{S\in\Omega_i}\alpha(S).
\]
If \(\pi_i>0\), the conditional distribution of $S$ given \(i\) is
\begin{equation}
 \alpha_i(S)
 \coloneqq\frac{\ind{\{i\in S\}}\,\alpha(S)}{\pi_i}
 \qquad(S\in\Omega).
 \label{eq:projection-conditional}
\end{equation}
\end{definition}

The indicator function \(\ind \{G\}\) equals one if statement \(G\) is true and zero otherwise, so \(\alpha_i\) is the distribution \(\alpha\) conditioned on the
event that the set contains \(i\), and it is supported on \(\Omega_i\).
When \(S\) appears inside a probability or an expectation with
subscript \(\alpha\) or \(\alpha_i\), it is a random set with that
distribution, independent of the codeword and the channel outputs in
\eqref{eq:communication-law}.

\subsection{Coordinate permutations and code symmetry}
\begin{definition}[Symmetry]
\label{def:symmetry}
A \emph{coordinate permutation} \(g\) is a bijection from \(J\) to
itself. It sends a subset \(S\) to \(gS=\{g(j):j\in S\}\), and sends a
vector \(x\) to the vector \(gx\) defined by
\((gx)_{g(j)}\coloneqq x_j\). It is an \emph{automorphism} of \(\cC\)
if \(g\cC=\cC\). Let \(G\) be a group of automorphisms of \(\cC\).
\begin{enumerate}[label=\textup{(\alph*)},leftmargin=*]
 \item \(G\) is \emph{transitive} if every position can be sent to
 every other position by some \(g\in G\).
 \item \(G\) is \emph{doubly transitive} if every ordered pair of
 distinct positions can be sent to every other ordered pair of distinct
 positions by some \(g\in G\).
 \item A projection distribution \(\alpha\) is \emph{\(G\)-invariant} if
 \(\alpha(gS)=\alpha(S)\) for all \(g\in G\) and \(S\in\Omega\).
\end{enumerate}
\end{definition}

Throughout, \(G\) denotes a group of automorphisms of \(\cC\).

\begin{example}[Orbit distributions]
\label{ex:orbit}
Fix \(S_0\in\Omega\), choose \(g\) uniformly from \(G\), and set
\(S=gS_0\). Then, for every \(T\in\Omega\),
\[
 \alpha(T)=\frac{|\{g\in G:gS_0=T\}|}{|G|}.
\]
Left multiplication by any \(g_0\in G\) shows \(\alpha(g_0T)=\alpha(T)\), so
\(\alpha\) is \(G\)-invariant. It is supported on the orbit
\(\{gS_0:g\in G\}\) of \(S_0\), whose projected codes have equal
dimensions because coordinate permutations are invertible linear maps.
This is the only kind of projection distribution used in our examples.
For Reed--Muller codes (Section~\ref{sec:capacity}), \(G\) consists of
the invertible affine maps of \(\F_2^m\), \(S_0\) is a subspace, and
the orbit consists of all affine subspaces of the same dimension.
\end{example}

\begin{lemma}[The inclusion probability of a target]
\label{lem:inclusion}
If \(G\) is transitive and \(\alpha\) is \(G\)-invariant, then the unconditional probability of  $i\in S$ is
\(\pi_i=M/N\) for every \(i\), and consequently
\[
 \alpha_i(S)=\frac NM\,\ind{\{i\in S\}}\alpha(S).
\]
\end{lemma}
\begin{proof}
Invariance and transitivity make all \(\pi_i\) equal. Their sum is
\[
 \sum_{i\in J}\pi_i
 =\sum_{S\in\Omega}\alpha(S)\sum_{i\in J}\ind{\{i\in S\}}
 =\sum_{S\in\Omega}\alpha(S)M=M.
\]
Each of the \(N\) equal numbers is therefore \(M/N\). Substitute in
\eqref{eq:projection-conditional}.
\end{proof}

\subsection{Coordinate loads and the effective number of projections}
\begin{definition}[Loads]
\label{def:loads}
Fix a target \(i\) with \(\pi_i>0\). The \emph{load} of a coordinate
\(j\ne i\) is
\[
 \lambda_i(j)\coloneqq\Prb_{\alpha_i}\{j\in S\}
             =\sum_{S\in\Omega_i:j\in S}\alpha_i(S).
\]
The \emph{maximum load} and the \emph{effective number of projections}
are
\begin{equation}
 \rho_i\coloneqq\max_{j\ne i}\lambda_i(j),\qquad
 \qe(i)\coloneqq1/\rho_i.
 \label{eq:loads}
\end{equation}
\end{definition}

\begin{lemma}[Properties of the loads]
\label{lem:loads}
Let \(\alpha\) be a projection distribution and let $\rho = \max_i \rho_i$.
\begin{enumerate}[label=\textup{(\alph*)},leftmargin=*]
 \item For every target \(i\) with \(\pi_i>0\), the loads satisfy
 \(\sum_{j\ne i}\lambda_i(j)=M-1\), and consequently
 \[
  \frac{M-1}{N-1}\le\rho_i\le1.
 \]
 \item If \(G\) is transitive and \(\alpha\) is \(G\)-invariant, then
 \(\rho_i = \rho\) is the same for every target \(i\).
 \item If, in addition, \(G\) is doubly transitive, then
 \(\lambda_i(j)=\rho_i=(M-1)/(N-1)\) for all \(j\ne i\).
\end{enumerate}
\end{lemma}
\begin{proof}
For part (a), every set in \(\Omega_i\) has \(M-1\) elements other than
\(i\), so
\[
 \sum_{j\ne i}\lambda_i(j)
 =\E_{\alpha_i}
       \left[\sum_{j\ne i}\ind{\{j\in S\}}\right]=M-1.
\]
The largest of \(N-1\) numbers is at least their average, and each load
is a probability.

For part (b), let \(g\in G\). Invariance gives \(\pi_{g(i)}=\pi_i\), so
\eqref{eq:projection-conditional} shows \(\alpha_{g(i)}(gS)=\alpha_i(S)\) and
therefore \(\lambda_{g(i)}(g(j))=\lambda_i(j)\). Thus \(g\) carries the
loads for \(i\) to the loads for \(g(i)\), and their maxima agree.

For part (c), let \(j,j'\ne i\). Double transitivity gives a \(g\in G\)
with \(g(i)=i\) and \(g(j)=j'\), and the identity in part (b) gives
\(\lambda_i(j')=\lambda_i(j)\). All \(N-1\) loads are therefore equal,
and part (a) gives their common value.
\end{proof}

Let \(\qe=1/\rho\). The situation in part (c) is known as
exact balance.

Consider a uniform distribution on \(L\) sets through \(i\), where each
projection fails with probability \(p\) on the BEC. If the failures were
independent, then \(p^L\) would be the probability that they all occur
simultaneously. For overlapping projections, let \(D_{\max}\) be
the largest number that share another coordinate. Then
\(\rho=D_{\max}/L\) and Finner's bound on their simultaneous failure is
\(p^{\qe}\), where \(\qe=1/\rho=L/D_{\max}\).
Thus, the theorems below
give \(p^{\qe}\) for overlapping projections, as \eqref{eq:rm13-bound}
did in the example, so \(\qe\) is the effective number
of independent projections in the family.

\begin{example}[Seven planes]
\label{ex:planes}
In the example of Section~\ref{sec:rm13}, the coordinates are the
vectors of \(\F_2^3\), the target is \(i=000\), and \(\alpha_i\) gives
probability \(1/7\) to each of the seven two-dimensional subspaces.
Each has \(M=4\) points, and
each nonzero point lies in three of them. The load $\lambda_i (j)$ is therefore
\(3/7\) for all $j\neq i$, so \(\rho=3/7\) and \(\qe=7/3\), the
exponent in \eqref{eq:rm13-bound}: the seven overlapping
projections are worth \(7/3\) independent ones.
\end{example}

\begin{example}[A sunflower]
\label{ex:sunflower}
Let the projections through \(i\) be sets \(S_1,\ldots,S_L\), called
petals, such that any two of them intersect in the same set \(K\),
called the kernel, and suppose that \(K\) contains a coordinate
\(j\ne i\). For example, the petals may be subspaces of \(\F_2^m\)
that pairwise intersect in a fixed subspace \(K\) of dimension at least
one. The coordinate \(j\) lies in every petal, so its load is one for
every distribution \(\alpha_i\) on the petals. Hence \(\rho_i =1\) and
\(\qe (i) =1\), however large \(L\) is: the whole family is worth one
projection. Two overlapping projections are the case \(L=2\).  Each kernel coordinate has one unit to
share among all the petals, so the weights of the petals sum to at most
one. The seven planes avoid the problem because no coordinate other
than the target is common to all of them.
\end{example}

\subsection{Fractional weights}
\begin{lemma}[Weights from loads]
\label{lem:weights}
Fix a target \(i\) with maximum load \(\rho_i\). Then, the weights
\begin{equation}
 w_i(S)\coloneqq\frac{\alpha_i(S)}{\rho_i}
 \qquad(S\in\Omega_i,\ \alpha_i(S)>0)
 \label{eq:weights}
\end{equation}
form a fractional matching (Definition~\ref{def:matching}) of the
coordinate set \(J\setminus\{i\}\) by the output sets
\(S\setminus\{i\}\), and their sum is \(1/\rho_i\).
\end{lemma}
\begin{proof}
For each \(j\ne i\), we have
\[
 \sum_{S\in\Omega_i:j\in S}w_i(S)
 =\lambda_i(j)/\rho_i \le1,\qquad
 \sum_{S\in\Omega_i}w_i(S)=\frac1\rho_i \sum_{S\in\Omega_i}\alpha_i(S)
 =\frac1\rho_i.\qedhere
\]
\end{proof}

Theorem~\ref{thm:finner} therefore applies with these weights. Dividing
by the maximum load is the largest rescaling of \(\alpha_i\) that gives a
fractional matching. The weights sum to \(\qe(i)\), which becomes the
exponent in the main bounds. They are not a probability distribution,
since their sum is usually larger than one, whereas the probabilities
\(\alpha_i(S)\) still sum to one. For the seven planes of
Example~\ref{ex:planes}, \(w_i(S)=(1/7)/(3/7)=1/3\).

\section{The initial bound: projections are informative on average}
\label{sec:seed}
In the example of Section~\ref{sec:rm13}, the ambiguity probability of
a projection was computed by hand. This section replaces that computation by
a bound that needs only the rate of the projected codes.
It proves that, on average over the projections through
\(i\), the channel outputs of a projection carry at least \(C(W)-R'\)
bits of information about \(X_i\). We call this the \emph{initial
bound}. It is weak for each projection, and Finner's inequality will
amplify it.

\subsection{The average rate and the symmetry hypothesis}
The average projected rate is the number
\begin{equation}
 R'\coloneqq\E_{\alpha}[R(S)]
    =\sum_{S\in\Omega}\alpha(S)\frac{K_S}{M}.
 \label{eq:average-rate}
\end{equation}
We assume \(R'\le R+\delta\), with \(\delta\ge0\). A stronger, simpler
sufficient condition is \(R(S)\le R+\delta\) for every positive-mass
set. The average condition is all that our main theorem needs.

In this section \(G\) is transitive and \(\alpha\) is \(G\)-invariant.
The distribution \(\alpha_i\) is obtained by conditioning \(\alpha\)
on \(i\in S\). By transitivity, the average extrinsic information at
this fixed target equals the average obtained by drawing a projection
under \(\alpha\) and then choosing a uniform coordinate in it.

\begin{example}[A target can be an exceptional position]
Let \(U\) and \(V\) be independent uniform bits and let the short
codeword be \((U,V,V)\). This code has dimension two and rate \(2/3\).
Its second and third coordinates protect each other, but the other
coordinates give no information at all about the first bit \(U\).
So a rate argument about the average position does not apply to a
chosen position.
\end{example}

\subsection{Initial bound via the chain rule}
The calculation adapts the weak-decoding argument of Abbe and Sandon~\cite[Lemma~2]{AbbeSandon} using the chain rule for mutual-information and the data processing inequality~\cite[Sections~2.5 and~2.8]{CoverThomas}.
It shows that a code of rate below capacity
cannot have all of its coordinates extrinsically uninformative. 

\begin{lemma}[Extrinsic information in one projection]
\label{lem:one-projection}
Let \(\cC\) be a code without any constant coordinates and let \(W\) be a BMS
channel. For every coordinate set \(S\) with \(|S|=M\),
\begin{equation}
 \sum_{j\in S}I_j(S)\ge M\bigl(C(W)-R(S)\bigr).
 \label{eq:sum-seed}
\end{equation}
Equivalently,
\(\sum_{j\in S}H(X_j\mid Y_{S\setminus\{j\}})\le M\bigl(1-C(W)+R(S)\bigr)\).
\end{lemma}
\begin{proof}
For \(j\in S\), write \(Y_{<j}=(Y_k)_{k\in S,\ k<j}\), using the order
inherited from \(J\). All information quantities use the communication
model \eqref{eq:communication-law} restricted to \(S\). We show
\begin{align}
 K_S\ \ge\ I(X_S;Y_S)
 &=\sum_{j\in S} I(X_S;Y_j\mid Y_{<j})\nonumber\\
 &=\sum_{j\in S}\bigl[C(W)-I(Y_j;Y_{<j})\bigr]\nonumber\\
 &\ge\sum_{j\in S}\bigl[C(W)-I_j(S)\bigr].
 \label{eq:one-projection-chain}
\end{align}
The first inequality is \(I(X_S;Y_S)\le H(X_S)=K_S\), and the first
equality is the chain rule. For the second equality, expand
\(I(X_S,Y_{<j};Y_j)\) by the chain rule in two orders:
\begin{align*}
 I(X_S,Y_{<j};Y_j)
 &=I(X_S;Y_j)
   +I(Y_{<j};Y_j\mid X_S)
  =C(W)+0,\\
 I(X_S,Y_{<j};Y_j)
 &=I(Y_{<j};Y_j)
   +I(X_S;Y_j\mid Y_{<j}).
\end{align*}
In the first line, \(Y_j\) depends on \(X_S\) only through
\(X_j\), so \(I(X_S;Y_j)=I(X_j;Y_j)=C(W)\),
and the conditional term is zero because the channel is memoryless.
For the last inequality in \eqref{eq:one-projection-chain},
\(Y_j-X_j-Y_{<j}\) is a Markov chain. Data processing,
followed by the addition of more channel outputs, gives
\[
 I(Y_j;Y_{<j})
 \le I(X_j;Y_{<j})
 \le I(X_j;Y_{S\setminus\{j\}})
 =I_j(S).
\]
Since \(K_S=MR(S)\), rearranging \eqref{eq:one-projection-chain} gives
\eqref{eq:sum-seed}. The second form follows from
\(H(X_j\mid Y_{S\setminus\{j\}})=1-I_j(S)\).
\end{proof}

The lemma is an average over the positions of one projected code.
If the channel can carry more information per symbol than the rate of the projected code, then some code symbols must be weakly predictable solely from the other channel outputs.
On the BEC, this is a relative of the area theorem for EXIT functions~\cite{AshikhminKramerTenBrink}.

\subsection{From the position average to a fixed target}
\begin{lemma}[The initial bound]
\label{lem:seed}
Let \(\cC\) be a code without any constant coordinates, let \(G\) be transitive, let
\(\alpha\) be \(G\)-invariant, and let \(W\) be a BMS channel. Then every
target \(i\) satisfies
\begin{align}
 \E_{\alpha_i}[I_i(S)]&\ge C(W)-R',\label{eq:seed-I}\\
 \E_{\alpha_i}[h_i(S)]&\le1-C(W)+R'.\label{eq:seed-h}
\end{align}
\end{lemma}
\begin{proof}
Define the number \(a_i\coloneqq\E_{\alpha_i}[I_i(S)]\).
A coordinate automorphism \(g\) preserves a uniform codeword and
relabels the identical channel uses. Therefore
\(I_{g(i)}(gS)=I_i(S)\). Since \(\alpha(gS)=\alpha(S)\) and
\(\pi_{g(i)}=\pi_i\), formula \eqref{eq:projection-conditional} shows that
\(a_{g(i)}=a_i\). Transitivity forces all \(a_i\) to be equal.

Now expand the expectations as finite sums with
\begin{align*}
 \sum_{j\in J}\pi_j a_j
 &=\sum_{j\in J}\sum_{S\in\Omega_j}\alpha(S)I_j(S)\\
 &=\sum_{S\in\Omega}\alpha(S)\sum_{j\in S}I_j(S)\\
 &=\E_{\alpha}\left[\sum_{j\in S}I_j(S)\right]\\
 &\ge M\left(C(W)-\E_{\alpha}[R(S)]\right).
\end{align*}
The final line
uses Lemma~\ref{lem:one-projection} for each fixed \(S\).
By Lemma~\ref{lem:inclusion}, the unconditional inclusion probability is
\(\pi_j=M/N\). Since every \(a_j=a_i\), the left side is \(Ma_i\).
Divide by \(M\) to obtain \eqref{eq:seed-I}. Equation
\eqref{eq:seed-h} follows from \(h_i(S)=1-I_i(S)\).
\end{proof}

The two main theorems share the hypotheses of this lemma and a bound on
the average projected rate. We collect them both here.

\begin{definition}[Admissible code]
\label{def:standing}
A rate $R\in (0,1)$ binary linear code \(\cC\) is called $(\delta,\rho)$-admissible if it satisfies the following conditions.
It has a transitive group \(G\) of automorphisms.
There is a distribution \(\alpha\) on \(M\)-element coordinate sets with \(2\le M\le N\) that is \(G\)-invariant, with conditional distributions
\(\alpha_i\) and maximum load at most \(\rho\).
Its average projected rate satisfies \(R'=\E_{\alpha}[R(S)]\le R+\delta\).
\end{definition}

\begin{corollary}[Initial bound with a gap]
\label{cor:seed-gap}
For a $(\delta,\rho)$-admissible code, if \(W\) is a BMS channel with
\(\Delta=C(W)-R-\delta>0\), then every target \(i\) satisfies
\begin{equation}
 \E_{\alpha_i}[h_i(S)]\le1-\Delta.
 \label{eq:seed-gap}
\end{equation}
\end{corollary}
\begin{proof}
A transitive code with a constant coordinate has rate zero, so the condition $R>0$ implies $\mathcal{C}$ has no constant coordinates.
Thus, the conclusion follows from \eqref{eq:seed-h} and \(R'\le R+\delta\).
\end{proof}

Individual projections need not decode reliably. This only says that
their average target uncertainty is bounded strictly below one.

\begin{remark}[Camellia codes]
For a camellia code with equal-sized petals, take \(\alpha\) uniform
on the petals. The camellia definition requires \(R(S)\le R+\delta\)
for every petal, which implies our average-rate condition \(R'\le R+\delta\).
Its correlation parameter bounds the conditional probability that a
petal through \(i\) contains a second coordinate \(j\) and the smallest valid correlation parameter is the largest maximum load \(\rho\).
Abbe and Sandon prove \(P_{\mathrm{loc}}=O(\sqrt\rho)\) as \(\rho\to0\) when the gap \(C-R-\delta\) stays bounded away from zero~\cite[Definition~3 and Theorem~1]{AbbeSandonCamellia}.
\end{remark}

\section{The binary erasure channel}
\label{sec:bec}
Section~\ref{sec:rm13} bounded the ambiguity probability of one bit of
\(\mathrm{RM}(1,3)\) by hand. This section carries out the same
argument for a general code, with the weights of
Section~\ref{sec:subsets} and the initial bound of
Section~\ref{sec:seed}.

\subsection{Erasure patterns and ambiguity}
Let \(0<\varepsilon<1\), so that the \(\operatorname{BEC}(\varepsilon)\) has
capacity \(1-\varepsilon\). As in Section~\ref{sec:rm13}, let \(\nu\)
be the joint law of the independent Bernoulli\((\varepsilon)\) erasure
indicators \(E=(E_j)_{j\in J}\), which are independent of the codeword
\(X\). For \(B\subseteq J\), the marginal \(\nu_B\) on \(E_B\) is given by
\[
 \nu_B(e_B)=\prod_{j\in B}
       \varepsilon^{e_j}(1-\varepsilon)^{1-e_j}.
\]
For a fixed target \(i\), the extrinsic erasure pattern is
\(E_{J\setminus\{i\}}\).

For a fixed erasure pattern and observed unerased values, the compatible
codewords form a translate of a linear subspace, because the difference
of two compatible codewords is a codeword that is zero at every
observed coordinate. The uniform prior on \(\cC\) remains uniform on
the compatible words, so their target coordinates are either all
equal or split equally between zero and one. The posterior entropy
of \(X_i\) is correspondingly zero or one bit.

\begin{definition}[Ambiguity event]
\label{def:ambiguity}
Bit \(i\) is \emph{extrinsically ambiguous} for an erasure pattern if there exists a codeword with a 1 in coordinate $i$ such that all other 1's in the codeword are covered by erasures.
Hence, the \emph{extrinsic ambiguity event} for target bit $i$ is defined to be
\begin{equation}
 F_i\coloneqq\left\{e\in \{0,1\}^{J\setminus\{i\}} :\ \exists c\in\cC,\ c_i=1,\quad
       \operatorname{supp}(c)\setminus\{i\}
                     \subseteq\{j:e_j=1\}\right\}
 \label{eq:bec-full-event}
\end{equation}
and the extrinsic erasure probability of bit \(i\) is
\(P_e(i)\coloneqq\nu_{J\setminus\{i\}}(F_i)\). For a set \(S\) containing \(i\), the event
\(A_i(S)\subseteq\{0,1\}^{S\setminus\{i\}}\) is defined by the same
support criterion but with words \(c'\in\cC|_S\), giving the erasure  probability
\(P_{e,S}(i)\coloneqq\nu_{S\setminus\{i\}}(A_i(S))\).
\end{definition}

\begin{lemma}[Ambiguity and entropy]
\label{lem:ambiguity}
For $S \subseteq J$ and $i \in S$, the following statements hold.
\begin{enumerate}[label=\textup{(\alph*)},leftmargin=*]
 \item Both values of \(X_i\) are compatible with the unerased outputs
 other than \(Y_i\) if and only if the erasure pattern lies in \(F_i\).
 Consequently, we have
 \begin{equation}
  P_e(i)=H(X_i\mid Y_{J\setminus\{i\}}),\qquad
  P_{e,S}(i)=H(X_i\mid Y_{S\setminus\{i\}})=h_i(S)
  \quad\text{for every }S\ni i.
  \label{eq:bec-local-p}
 \end{equation}
 \item For every \(S\) containing $i$, we have
 \(F_i\subseteq\{e:e_{S\setminus\{i\}}\in A_i(S)\}\).
\end{enumerate}
\end{lemma}
\begin{proof}
For part (a), a word \(c\) as in \eqref{eq:bec-full-event} can be added
to any compatible word, changing the target without changing any
observed value. Conversely, two compatible words with different targets
have a difference of exactly this kind. Hence ambiguity depends only on
the erasure pattern, not the transmitted values, and the zero-or-one
posterior entropy above gives the first identity. The second is the
same statement for the code \(\cC|_S\), on which \(X_S\) is uniform.

For part (b), when \(F_i\) occurs, there are two codewords with
different values at \(i\) that agree with all observed unerased outputs.
Their restrictions to \(S\) still differ at \(i\) and agree with every
observed unerased output in \(S\setminus\{i\}\). Thus the restricted
erasure pattern belongs to \(A_i(S)\).
\end{proof}

Part (a) agrees with Definition~\ref{def:errors}. With a fair
independent coin used to resolve ambiguous binary ties, the optimal
extrinsic bit error is \(P_b(i)=\tfrac12P_e(i)\). Part (b) says that
whenever the full code is ambiguous about \(X_i\), every projection is
ambiguous too.

\subsection{The erasure bound}
\begin{theorem}[Fixed-bit BEC bound]
\label{thm:bec}
For a code that is  $(\delta,\rho)$-admissible under Definition~\ref{def:standing}, if
\(\Delta=1-\varepsilon-R-\delta>0\), then every target \(i\) satisfies
\begin{equation}
 P_e(i)
 \le\prod_{S:\,\alpha_i(S)>0}h_i(S)^{\alpha_i(S)/\rho}
 \le(1-\Delta)^{1/\rho}\le\exp(-\Delta/\rho).
 \label{eq:bec-main}
\end{equation}
\end{theorem}
\begin{proof}
By Lemma~\ref{lem:weights}, the weights \(w_i(S)=\alpha_i(S)/\rho\) form
a fractional matching of the erasure coordinates \(J\setminus\{i\}\).
By Lemma~\ref{lem:ambiguity}(b), whenever \(E_{J\setminus\{i\}}\in F_i\),
the event \(E_{S\setminus\{i\}}\in A_i(S)\) occurs for every projection
\(S\) through \(i\). Corollary~\ref{lem:event} therefore gives
\[
 P_e(i)
 \le\prod_{S:\alpha_i(S)>0}P_{e,S}(i)^{\alpha_i(S)/\rho}.
\]
Since \(P_{e,S}(i)=h_i(S)\) by Lemma~\ref{lem:ambiguity}(a), this is the
first inequality. The weighted arithmetic--geometric mean inequality for nonnegative numbers and the
initial bound \eqref{eq:seed-gap} give
\[
 \prod_Sh_i(S)^{\alpha_i(S)}
 \le\sum_S\alpha_i(S)h_i(S)
 =\E_{\alpha_i}[h_i(S)]\le1-\Delta,
\]
which is the second inequality after raising both sides to the power
\(1/\rho\). The last step of \eqref{eq:bec-main} uses
\(\ln(1-x)\le-x\) for \(0\le x<1\).
\end{proof}

In terms of the effective number of projections, the second bound is
\((1-\Delta)^{\qe}\). Including \(Y_i\) makes the ambiguity
probability exactly \(\varepsilon P_e(i)\), since \(E_i\) is
independent of the other erasures.

\section{Binary memoryless symmetric channels}
\label{sec:bms}
On the erasure channel, if the full decoder finds the target bit
ambiguous, then every projection finds it ambiguous as well. On a
general BMS channel, a projection can favor the transmitted bit even
when the combined evidence favors the wrong value. We therefore use the
likelihood ratio from each projection to measure how strongly it favors
one value over the other. The decoder combines the logarithms of these
ratios, and Finner's inequality bounds an exponential moment of that sum.

\subsection{Hypothesis testing}

Let \(\mathcal Y'\) be the observation space. To decide whether a bit
\(U\) is zero or one, we observe \(Y'\) taking values in \(\mathcal Y'\).
For \(b\in\{0,1\}\), let \(q_b\) be the conditional mass function or
density of \(Y'\) on \(\mathcal Y'\) given \(U=b\).
For brevity, we write expressions involving the observation using
integrals. For discrete observations, each integral is replaced by a sum
over the possible values of \(Y'\).

\begin{definition}[Binary hypothesis testing]
\label{def:local-L-Z}
The \emph{log-likelihood ratio} (LLR)
\(\Lambda\colon\mathcal Y'\to\overline{\mathbb R}\) and the
\emph{Bhattacharyya parameter} \(Z\) are given by
\begin{equation}
 \Lambda(y')\coloneqq\log_2\frac{q_0(y')}{q_1(y')},\qquad
 Z\coloneqq\int_{\mathcal Y'}\sqrt{q_0(y')q_1(y')}\,dy'.
 \label{eq:local-L-Z}
\end{equation}
When the two hypotheses are equally likely, the posterior probability
of hypothesis \(1\) is \(\Phi\colon\mathcal Y'\to[0,1]\), given by
Bayes' rule as
\[
 \Phi(y')\coloneqq\Prb\{U=1\mid Y'=y'\}
 =\frac{q_1(y')}{q_0(y')+q_1(y')}
 =\frac{1}{1+2^{\Lambda(y')}}.
\]
These formulas for \(\Lambda\) and \(\Phi\) apply wherever
\(q_0(y')+q_1(y')>0\), with the extended-real values of the logarithm
when one likelihood vanishes. Where both likelihoods vanish, the values
of \(\Lambda\) and \(\Phi\) may be chosen arbitrarily.
\end{definition}

The LLR describes the evidence at a particular observation, while
\(Z\) measures the overlap of the two distributions. It is easy to see that $Z\geq 0$ with equality if and only if their supports are essentially disjoint. By Cauchy-Schwarz, one finds  $Z\leq 1$ with equality if and only if they coincide.
For equally likely hypotheses, the MAP rule chooses zero when
\(\Lambda(y')>0\) and one when \(\Lambda(y')<0\), with an independent
fair coin to break ties. At each observation the smaller of the two
likelihoods contributes to the error, so the average error probability is
\[
 \mathcal E(q_0,q_1)
 =\frac12\int\min\{q_0(y'),q_1(y')\}\,dy'
 \le\frac Z2.
\]
The inequality follows because the smaller of two nonnegative numbers
is at most their geometric mean. This gives a first reason to use \(Z\)
when comparing the quality of the extrinsic estimates.

When we combine projections, we will use the Bhattacharyya parameter
as an exponential moment of the LLR.

\begin{lemma}[Bhattacharyya parameter]
\label{lem:bhattacharyya-moment}
For the binary test of Definition~\ref{def:local-L-Z}, define
\(f(y')=2^{-\Lambda(y')/2}\) where \(q_0(y')>0\) and set \(f(y')=0\)
elsewhere. Then \(\E_{q_0}[f(Y')]=Z\).
\end{lemma}
\begin{proof}
On the support of \(q_0\), the product \(q_0f\) equals
\(\sqrt{q_0q_1}\), and both expressions vanish elsewhere. Thus
\[
 \E_{q_0}[f(Y')]=\int_{\mathcal Y'}\sqrt{q_0(y')q_1(y')}\,dy'=Z.
 \qedhere
\]
\end{proof}

By definition,  \(\Lambda(y')\le0\) implies \(f(y')\ge1\) and,  under hypothesis zero, this set includes all observations at which the MAP rule might make an error.

The initial bound in Section~\ref{sec:seed} controls the average
extrinsic entropy of the projections. The next lemma connects that
entropy to the moment above.

\begin{lemma}[Bhattacharyya parameter and entropy]
\label{lem:Z-h}
For equally likely hypotheses,
\begin{equation}
 Z^2\le H(U\mid Y').
 \label{eq:Z-h}
\end{equation}
\end{lemma}
\begin{proof}
Let \(\bar q=(q_0+q_1)/2\) be the unconditional distribution of the
observation. In terms of the posterior \(\Phi\), we have
\begin{align*}
 H(U\mid Y')&=\E_{\bar q}[h_2(\Phi(Y'))],\\
 Z&=\E_{\bar q}\!\left[2\sqrt{\Phi(Y')(1-\Phi(Y'))}\right].
\end{align*}
The first identity is the conditional entropy formula. For the second,
multiplying the integrand by \(\bar q(y')\) gives
\(\sqrt{q_0(y')q_1(y')}\). Cauchy--Schwarz and Tops{\o}e's bound
\(4u(1-u)\le h_2(u)\)~\cite[Theorem~1.2]{Topsoe} give
\[
 Z^2\le\E_{\bar q}[4\Phi(Y')(1-\Phi(Y'))]
 \le H(U\mid Y').\qedhere
\]
\end{proof}

This gives \(Z\le\sqrt{H(U\mid Y')}\) which halves the exponent in the general BMS bound in comparison to the BEC case where $Z=H(U\mid Y')$.

\subsection{Local output distribution}
Fix a projection \(S\subseteq J\) and a target \(i\in S\). Set
\(\mathcal Y'=\mathcal Y^{|S|-1}\), with coordinates in the order
inherited from \(J\). The extrinsic decoder tests the two values of
\(X_i\) using the observation \(Y_{S\setminus\{i\}}\in\mathcal Y'\).

Since \(X_S\) is uniform on \(\cC|_S\), conditioning on \(X_i=b\) makes
\(X_S\) uniform on
\[
 \mathcal D_{S,b}\coloneqq\{c'\in\cC|_S:c'_i=b\},\qquad b\in\{0,1\}.
\]
The code is linear and the target coordinate is not constant, so
these two sets are cosets of the same subspace and each has
\(2^{K_S-1}\) words. For \(y'=(y_j)_{j\in S\setminus\{i\}}\in\mathcal Y'\),
averaging the memoryless channel law over the coset gives
\begin{equation}
 q_b(y')
 =p_{Y_{S\setminus\{i\}}\mid X_i}(y'\mid b)
 =2^{-(K_S-1)}
       \sum_{c'\in\mathcal D_{S,b}}
            \prod_{j\in S\setminus\{i\}}W(y_j\mid c'_j).
 \label{eq:local-mixtures}
\end{equation}

We apply the binary test to these conditional laws. The subscript
\(S,i\) records the projection and target in the resulting LLR
\(\Lambda_{S,i}\) and Bhattacharyya parameter \(Z_{S,i}\). The
posterior probability of hypothesis \(1\) is the extrinsic estimate
\(\Phi_i^S(y')\) of Definition~\ref{def:extrinsic}. In particular,
\begin{equation}
 \Lambda_{S,i}(y')=\log_2\frac{1-\Phi_i^S(y')}{\Phi_i^S(y')},
 \qquad Z_{S,i}^2\le h_i(S).
 \label{eq:Phi-Lambda}
\end{equation}
The entropy inequality follows from Lemma~\ref{lem:Z-h}.
Lemma~\ref{lem:bhattacharyya-moment} gives the exponential moment
\[
 \E_{q_0}[2^{-\Lambda_{S,i}(Y')/2}]=Z_{S,i}.
\]
The next subsection uses symmetry to evaluate that same moment under
the output law for the all-zero codeword.

\subsection{Symmetry and the all-zero codeword}
Conditioning on \(X_i=0\) still leaves a mixture over projected
codewords, so the observed coordinates can be dependent under \(q_0\).
When the entire all-zero word is transmitted, the channel outputs are
independent. This gives the product distribution needed for Finner's
inequality.

\begin{definition}[All-zero reference distribution]
\label{def:allzero}
For target \(i\), the \emph{all-zero reference distribution} on
\(\mathcal Y^{J\setminus\{i\}}\) is
\begin{equation}
 \mu^{(i)}(y_{J\setminus\{i\}})\coloneqq\prod_{j\in J\setminus\{i\}}W(y_j\mid0).
 \label{eq:allzero-reference}
\end{equation}
Its marginal on \(S\setminus\{i\}\) is denoted by
\(\mu^{(i)}_{S\setminus\{i\}}\).
\end{definition}

Let \(\tau\) be the channel symmetry from Section~\ref{sec:coding}.
For a binary word \(c\), let \(\tau_c\) apply \(\tau\) to each observed
coordinate \(j\) for which \(c_j=1\), leaving the other coordinates unchanged. By memorylessness, this relabeling sends the output law for
the all-zero word to the output law for \(c\).

\begin{lemma}[All-zero codeword]
\label{lem:allzero}
Let \(\cC\) be a binary linear code used on a BMS channel. Fix
\(S\subseteq J\) and \(i\in S\) where the target coordinate is not
constant, and write \(Y'=Y_{S\setminus\{i\}}\).
\begin{enumerate}[label=\textup{(\alph*)},leftmargin=*]
 \item Let \(c'\in\cC|_S\). At observations where at least one
 likelihood is positive, the relabeling \(\tau_{c'}\) preserves the
 LLR \(\Lambda_{S,i}\) if \(c'_i=0\) and reverses its sign if \(c'_i=1\).
 \item The exponential moment under the all-zero reference satisfies
 \begin{equation}
  \E_{\mu^{(i)}_{S\setminus\{i\}}}[2^{-\Lambda_{S,i}(Y')/2}]=Z_{S,i}.
  \label{eq:moment-identity}
 \end{equation}
\end{enumerate}
\end{lemma}
\begin{proof}
Adding \(c'\) maps the coset \(\mathcal D_{S,b}\) onto
\(\mathcal D_{S,b+c'_i}\), where the addition is modulo two.
Relabeling the outputs by \(\tau_{c'}\) therefore preserves both
conditional laws if \(c'_i=0\) and exchanges them if \(c'_i=1\).
Taking the log-likelihood ratio gives the first claim. A projected word with
\(c'_i=1\) thus supplies the involution that makes the projection test
symmetric.

For the second claim, every component of \(q_0\) is obtained from the
all-zero component by a relabeling with \(c'_i=0\). By the first
claim, each such relabeling preserves \(2^{-\Lambda_{S,i}/2}\).
Its expectation is consequently the same in every component and in
their mixture \(q_0\), where Lemma~\ref{lem:bhattacharyya-moment} gives
\(Z_{S,i}\). Since the all-zero component has positive weight in
\(q_0\), the likelihood \(q_0(Y')\) is positive almost surely under
the reference distribution.
\end{proof}

\subsection{The BMS bound}

\begin{lemma}[Product bound for a fixed target]
\label{lem:bms-product}
Let \(\cC\) be a binary linear code used on a BMS channel and fix
a target \(i\) whose coordinate is not constant. Suppose a family of
projections through \(i\) has positive weights \(w_i(S)\) that form a
fractional matching on the corresponding output sets \(S\setminus\{i\}\).
Then
\[
 P_b(i)\le\prod_S Z_{S,i}^{w_i(S)},
\]
where the product runs over the weighted projections.
\end{lemma}
\begin{proof}
For a projection \(S\subseteq J\) and target \(i\in S\), define
\[
 f_{S,i}(y')\coloneqq
 \begin{cases}
  2^{-\Lambda_{S,i}(y')/2},&q_0(y')>0,\\
  0,&q_0(y')=0,
 \end{cases}
 \qquad y'\in\mathcal Y^{|S|-1},
\]
where \(q_0\) is the conditional law in \eqref{eq:local-mixtures} for
this projection and target. Now fix \(i\). All sums and products
below run over the weighted projections. The decoder combines the
extrinsic estimates by computing the weighted sum of their LLRs,
\[
 T_i(y)\coloneqq\sum_S w_i(S)\Lambda_{S,i}(y_{S\setminus\{i\}}),
 \qquad y\in\mathcal Y^{J\setminus\{i\}}.
\]
For observations where the weighted sum is defined, the decoder chooses according to its sign and breaks ties by an independent fair coin.
If the sum is undefined, the symmetry argument below shows the observations have probability zero.

First consider transmission of the all-zero word. Under \(\mu^{(i)}\),
the conditional likelihood \(q_0\) for every projection is positive
almost surely by Lemma~\ref{lem:allzero}. Each LLR can therefore be
finite or \(+\infty\), and the weighted sum is well defined. For any
transmitted word \(c\), the relabeling \(\tau_c\) carries the all-zero
output law to the output law for \(c\). Applying
Lemma~\ref{lem:allzero}(a) to each \(c_S\) shows that this relabeling
preserves the score when \(c_i=0\) and reverses its sign when \(c_i=1\).
In both cases, the probability of a wrong decision is the same as under
all-zero transmission, including the contribution from ties.

Under all-zero transmission, a wrong decision requires \(T_i\le0\).
Under \(\mu^{(i)}\), we have
\(2^{-T_i/2}=\prod_S f_{S,i}(Y_{S\setminus\{i\}})^{w_i(S)}\) almost
surely. Markov's inequality bounds the probability of \(T_i\le0\) by
the expectation of this product. The weights form a fractional
matching on the observed coordinates, so Finner's inequality
(Theorem~\ref{thm:finner}) and Lemma~\ref{lem:allzero}(b) give
\begin{align*}
 \mu^{(i)}\{T_i\le0\}
 &\le\E_{\mu^{(i)}}[2^{-T_i/2}]\\
 &\le\prod_S\left(
   \E_{\mu^{(i)}_{S\setminus\{i\}}}[f_{S,i}(Y_{S\setminus\{i\}})]
 \right)^{w_i(S)}
 =\prod_S Z_{S,i}^{w_i(S)}.
\end{align*}
The extrinsic bit-MAP decoder minimizes the error probability, so this
product also bounds \(P_b(i)\).
\end{proof}

\begin{theorem}[Fixed-bit BMS bound]
\label{thm:bms}
For a code that is $(\delta,\rho)$-admissible under Definition~\ref{def:standing}, if
\(W\) is a BMS channel with \(\Delta=C(W)-R-\delta>0\), then every
target \(i\) satisfies
\begin{equation}
 P_b(i)
 \le\prod_{S:\,\alpha_i(S)>0} Z_{S,i}^{\alpha_i(S)/\rho}
 \le(1-\Delta)^{1/(2\rho)}
 \le\exp[-\Delta/(2\rho)].
 \label{eq:bms-main}
\end{equation}
\end{theorem}
\begin{proof}
By Lemma~\ref{lem:weights}, the weights \(w_i(S)=\alpha_i(S)/\rho\) on
projections with \(\alpha_i(S)>0\) form a fractional matching on the output
sets \(S\setminus\{i\}\). Lemma~\ref{lem:bms-product} gives the first
inequality.

The projection entropy bound in \eqref{eq:Phi-Lambda} gives
\(Z_{S,i}\le\sqrt{h_i(S)}\). With \(w_i(S)=\alpha_i(S)/\rho\), we bound
the weighted geometric mean of the entropies by their weighted arithmetic
mean, as in the BEC proof. The initial bound \eqref{eq:seed-gap} then gives
\begin{align*}
 \prod_S Z_{S,i}^{w_i(S)}
 &\le\left(\prod_S h_i(S)^{\alpha_i(S)}\right)^{1/(2\rho)}\\
 &\le\left(\E_{\alpha_i}[h_i(S)]\right)^{1/(2\rho)}\\
 &\le(1-\Delta)^{1/(2\rho)}
 \le\exp[-\Delta/(2\rho)].
\end{align*}
The last inequality uses \(1-\Delta\le e^{-\Delta}\).
\end{proof}

On the BEC, the posterior \(\Phi_i^S\) takes only the values
\(0,\tfrac12,1\). At each of these values we have
\[
 2\sqrt{\Phi_i^S(1-\Phi_i^S)}=h_2(\Phi_i^S).
\]
Averaging over the projection outputs gives \(Z_{S,i}=h_i(S)\), so the
product bound and the weighted geometric mean give
\((1-\Delta)^{1/\rho}\), with the same exponent as the erasure bound
\eqref{eq:bec-main}. On any BMS channel, including \(Y_i\) can only reduce
the MAP error, so the bound also holds for bit-MAP decoding using all
channel outputs.

\section{Block error and Reed--Muller codes}
\label{sec:capacity}

\subsection{Block decoding and limits of code sequences}
The block-error probability is the probability that at least one
symbol of the decoded word is wrong. Decode each bit by its own
extrinsic MAP rule. The probability that any bit is wrong is at most
\(\sum_iP_b(i)\). On the BEC a wrong decision requires ambiguity, so
the probability that any bit is wrong is also at most
\(\sum_iP_e(i)\). The block-MAP decoder has the smallest
block-error probability $P_{\mathrm{block}}$ of any decoder. Therefore, Theorems~\ref{thm:bec}
and~\ref{thm:bms} give
\begin{align}
 P_{\mathrm{block}}
 &\le N\exp(-\Delta/\rho)
 &&\text{on the BEC},\label{eq:block-bec}\\
 P_{\mathrm{block}}
 &\le N\exp[-\Delta/(2\rho)]
 &&\text{on a BMS channel}.\label{eq:block-bms}
\end{align}
Transitivity ensures that the same \(\rho\) and initial bound apply at
every coordinate.

\begin{corollary}
\label{cor:sequences}
Let \(\cC_n\) be codes of lengths \(N_n\) and rates \(R_n\) that are $(\delta_n,\rho_n)$-admissible under Definition~\ref{def:standing}. Let \(W\) be
a BMS channel with \(\Delta_n\coloneqq C(W)-R_n-\delta_n>0\). Then
\[
 P_{\mathrm{block}}(\cC_n,W)
 \le\exp\left(\ln N_n-\frac{\Delta_n}{2\rho_n}\right).
\]
In particular, if the argument of the exponential tends to $-\infty$, then the block-error probability tends to zero.
On the BEC the factor two can be removed.
\end{corollary}

A family achieves capacity if it has vanishing error at every fixed
limiting rate below the channel capacity. The gap \(C(W)-R_n\) is split
between the rate allowance \(\delta_n\) and the remainder \(\Delta_n\).
For Reed--Muller codes with uniform affine-flat projections, larger
flats reduce the projected-rate increase and increase the maximum load.
Section~\ref{sec:rm-proof} chooses the flat dimension to balance these effects.

\subsection{Reed--Muller codes}
\label{sec:rm-def}
The binary code \(\mathrm{RM}(r,m)\) evaluates all multilinear
polynomials of total degree at most \(r\) at the points of \(J=\F_2^m\).
Use lexicographic order with \(0<1\), which agrees with the order of
the binary integer labels \(0,\ldots,2^m-1\). The variables
\(x_1,\ldots,x_m\) are indexed by \([m]\coloneqq\{1,\ldots,m\}\).
A multilinear monomial \(\prod_{j\in A}x_j\) with \(A\subseteq[m]\)
has total degree \(|A|\). Powers larger than one are unnecessary
because \(x_j^2=x_j\) on \(\F_2\).
There are \(2^m\) evaluation points and
\[
 K(r,m)\coloneqq\sum_{i=0}^{\min(r,m)}\binom mi
\]
linearly independent monomial vectors. 
Thus the rate is
\begin{equation}
 R(r,m)=\frac{1}{2^m} K(r,m).
 \label{eq:rm-rate}
\end{equation}

An affine coordinate map on the evaluation points has the form
\(x\mapsto Ax+b\), where \(A\) is an invertible \(m\)-by-\(m\)
matrix over \(\F_2\). Substitution preserves total degree, and reducing
powers using \(x_j^2=x_j\) cannot increase it. Hence such maps are
code automorphisms. They act doubly transitively: after translating
one point to zero, an invertible linear map can send any nonzero
difference vector to any other.

\subsection{Affine flats and their projected rates}

Fix an integer \(0\le t<m\) and let \(d=m-t\). An affine \(d\)-flat is a translate of a \(d\)-dimensional vector subspace of \(\F_2^m\). Choose the distribution over projections \(\alpha\) to be uniform on this collection of  flats.
Then, $\alpha$ is invariant under the affine automorphism group.
Every such flat can be carried to
\(\{x_{d+1}=\cdots=x_m=0\}\). Restricting a degree-\(r\) polynomial
there gives a degree-\(r\) polynomial on \(d\) variables, and every
such polynomial extends by ignoring the other variables. Therefore
\[
 \cC|_S\cong\mathrm{RM}(r,m-t),\qquad M=2^{m-t},
\]
where \(\cong\) means equality after relabeling coordinates.
The affine group is doubly transitive on the original coordinate set,
so Lemma~\ref{lem:loads}(c) gives
\begin{equation}
 \rho=\frac{2^{m-t}-1}{2^m-1},\qquad
 \rho^{-1}\ge2^t.
 \label{eq:rm-rho}
\end{equation}

It remains to check that the projected rate does not rise too much.
Let \(V_1,\ldots,V_m\) be independent fair bits.
Equation~\eqref{eq:rm-rate} says
\[
 R(r,m)=\Prb\left\{\sum_{j=1}^mV_j\le r\right\}.
\]
Put \(V'=\sum_{j=1}^{m-t}V_j\) and
\(V''=\sum_{j=m-t+1}^mV_j\). Since \(0\le V''\le t\),
\[
 0\le\Prb\{V'\le r\}-\Prb\{V'+V''\le r\}
 \le\Prb\{r-t<V'\le r\}.
\]
The last event includes
at most \(t\) integer values of \(V'\). Each binomial point probability
is at most \(\sqrt{2/(3(m-t))}\), as proved in
Appendix~\ref{app:elementary}. Hence
\begin{equation}
 0\le R(r,m-t)-R(r,m)
 \le t\sqrt{\frac{2}{3(m-t)}}.
 \label{eq:rm-inflation}
\end{equation}
This bound is uniform in \(r\).

\subsection{Proof of the main theorem}
\label{sec:rm-proof}

We prove Theorem~\ref{thm:rm-intro}. Recall that
\(\gamma_m=C(W)-R_m\) is the gap to capacity, and put
\[
 a\coloneqq\sqrt{3m/2},\qquad \kappa\coloneqq\gamma_ma.
\]
As before, \(\delta\) denotes the rate allowance of
Theorem~\ref{thm:bms}, so the gap splits as \(\gamma_m=\delta+\Delta\).

If \(2^{\kappa-5}\le m^{3/2}\ln2\), the right side of the theorem is at least
one and there is nothing to prove. Otherwise \(\kappa>4\). Since \(\gamma_m\le1\),
also \(\kappa\le a\), and \(a>4\) forces \(m\ge11\).

Choose \(t\coloneqq\lfloor \kappa\rfloor-3\), so that
\(1\le t\le \kappa-3\) and \(t>\kappa-4\). Then \(t\le a\le0.4\,m\).
In particular, \(M=2^{m-t}\ge2\). We have \(0<R_m<1\) because the
code contains the constant words and \(\gamma_m>0\).
By \eqref{eq:rm-inflation}, the projected rate exceeds \(R_m\) by at
most
\[
 \delta\coloneqq t\sqrt{\frac{2}{3(m-t)}}
 =\frac ta\Bigl(1-\frac tm\Bigr)^{-1/2}
 \le\frac ta\Bigl(1+\frac tm\Bigr)
 \le\frac{t+3/2}{a}.
\]
The first inequality is \((1-u)^{-1/2}\le1+u\) for \(0\le u\le0.6\), and
the second uses \(t^2\le a^2=3m/2\). The remaining gap is
\[
 \Delta=\gamma_m-\delta\ge\frac{\kappa-t-3/2}{a}\ge\frac{3}{2a}>0.
\]
By \eqref{eq:rm-rho}, \(\rho^{-1}\ge2^t>2^{\kappa-4}\). Since \(N=2^m\), the
block bound \eqref{eq:block-bms} gives
\begin{equation}
 P_{\mathrm{block}}(\mathrm{RM}(r_m,m),W)
 \le\exp\left(m\ln2-\frac{\Delta}{2\rho}\right)
 \le\exp\left(m\ln2-\frac{3}{2a}\,2^{\kappa-5}\right).
 \label{eq:rm-block}
\end{equation}
This proves the theorem, because \(3/(2a)=\sqrt{3/(2m)}\ge1/\sqrt m\).
The bound is uniform in the orders \(r_m\). Orders with rates
approaching any desired \(R\) exist because consecutive rates in
\eqref{eq:rm-rate} differ by a binomial point mass, whose maximum is
\(O(m^{-1/2})\) by Appendix~\ref{app:elementary}.

\begin{remark}[Splitting the gap]
The choice of \(t\) trades the two parts of the gap against each other.
Using \(1/\rho\ge2^t\), the term \(\Delta/(2\rho)\) in the block-error bound
is at least \(\Delta\,2^{t-1}\). Treat \(t\) as a real number and use
\(\delta\approx t/a\). The resulting approximation to this lower bound
is \((\gamma_m-t/a)\,2^{t-1}\), which is largest when
\(\Delta=\gamma_m-t/a=1/(a\ln2)\). Almost all of the gap is spent on the rate
allowance, and only a remainder of order \(1/\sqrt m\) is kept. The
resulting exponent is \(2^{\kappa}/(2e\ln2\cdot a)\approx2^{\kappa-2}/a\).
The exponent used in \eqref{eq:rm-block} is roughly six times smaller
than this heuristic value.
\end{remark}

\subsection{Practical implications}
\label{sec:rm-practical}
At a fixed codimension, the error bound depends on the projected rate and the maximum load.
In some cases, a much smaller set of projections can achieve the same $\qe$.

\begin{definition}[Affine orbit of a subspace]
\label{def:rm-affine-orbit}
Fix a codimension \(1\le t<m\), let \(g=\gcd(m,t)\), and identify
the coordinate set \(J=\F_2^m\) with \(\F_{2^m}\) as a binary vector
space. Since \(g\mid m\), the field \(\F_{2^g}\) is a subfield of
\(\F_{2^m}\). Choose a basis of \(\F_{2^m}\) over \(\F_{2^g}\) so that
each element is represented as a row of length \(m/g\). Let
\(k=(m-t)/g\), choose \(k\) linearly independent rows \(u_1,\ldots,u_k\)
over \(\F_{2^g}\), and let \(U\) be their span over \(\F_{2^g}\).

Let \(\mathcal T_g\) contain one representative of each coset of
\(\F_{2^g}^{\times}\) in \(\F_{2^m}^{\times}\). The projection
distribution \(\alpha\) is uniform on the distinct affine flats
\[
 \{b+aU:b\in\F_{2^m},\ a\in\mathcal T_g\}.
\]
Here \(aU=\{au:u\in U\}\), with multiplication in \(\F_{2^m}\).
\end{definition}

For an explicit binary generator matrix, take a binary basis
\(\beta_1,\ldots,\beta_g\) of \(\F_{2^g}\). For each row \(u_j\), form
the \(g\) rows \(\beta_1u_j,\ldots,\beta_gu_j\) and expand their entries
in that binary basis. These \(kg=m-t\) binary rows span \(U\). A binary
relation among them groups into an \(\F_{2^g}\)-linear relation among
the \(u_j\). Their independence forces each grouped coefficient to be
zero, and the independence of the \(\beta_s\) then forces each binary
coefficient to be zero.

Multiplication by a nonzero element of \(\F_{2^g}\) leaves \(U\)
unchanged. Thus the representatives in \(\mathcal T_g\) give the same
affine orbit as using all nonzero multipliers. Every flat in this
orbit has projected rate \(R(r,m-t)\).

\begin{lemma}[Exact balance and minimum size]
\label{lem:rm-affine-orbit}
The family in Definition~\ref{def:rm-affine-orbit} has exact balance.
Its maximum load and the number of flats through each target are
\[
 \rho=\frac{2^{m-t}-1}{2^m-1},\qquad
 L=\frac{2^m-1}{2^g-1}.
\]
Among equally weighted families of binary affine flats of codimension
\(t\) with exact balance through a target, \(L\) is the minimum size
through that target.
\end{lemma}
\begin{proof}
Under the identification of \(J\) with \(\F_{2^m}\), fix a target
\(i\in J\) and let \(j,j'\in J\setminus\{i\}\). The map
\(x\mapsto i+\frac{j'-i}{j-i}(x-i)\) fixes \(i\), sends \(j\) to \(j'\),
and permutes the flats in the orbit. Hence every coordinate other
than \(i\) has the same load. Each flat through \(i\) contains
\(2^{m-t}-1\) other coordinates, so their common load is
\((2^{m-t}-1)/(2^m-1)\).

In any equally weighted family with exact balance at \(i\), let \(L'\)
be the number of flats through \(i\). Each other coordinate occurs in
exactly \(L'\rho\) of them, so \(L'\rho\) is an integer. The Euclidean
algorithm gives \(\gcd(2^{m-t}-1,2^m-1)=2^g-1\), so the reduced
denominator \(L\) of \(\rho\) must divide \(L'\).

In the orbit, each direction \(aU\) gives exactly one flat \(i+aU\)
through \(i\). There are \(L\) representatives in \(\mathcal T_g\),
so there are at most \(L\) flats through \(i\). The lower bound forces
equality.
\end{proof}

The orbit has the same load as \eqref{eq:rm-rho}, so it gives the same
exponent in the error bound at the chosen codimension.

\begin{remark}[Extension-field hyperplanes]
When \(t\mid m\), we have \(g=t\), and \(U\) has codimension one
over \(\F_{2^t}\). In this case the orbit consists of all affine
hyperplanes in \(\F_{2^t}^{\,m/t}\). Indeed, the number of hyperplane
directions is \((2^m-1)/(2^t-1)=L\).
\end{remark}

\begin{example}[Projection counts]
For \(m=6\) and \(t=4\), take \(U\) to be a line over \(\F_4\) in
\(\F_{64}\). The orbit gives \(21\) flats through each target, and
every other coordinate occurs in exactly one of them.

For \(m=12\) and \(t=3\), the full binary family has
\(\prod_{a=0}^{t-1}(2^{m-a}-1)/(2^{t-a}-1)=408{,}345{,}795\)
projections through each target, and the orbit has \(585\). This
significantly reduces the number of local extrinsic decoding problems per target at the same projected rate and exponent
in the error bound.
\end{example}

The cost of each local decoding problem depends on how its extrinsic likelihood ratio is computed. Recursive projection-aggregation (RPA) forms soft observations on cosets, recursively decodes lower-order RM codes, and aggregates the results. At order one, a fast Hadamard transform implements maximum-likelihood decoding~\cite[Algorithm~1 and Section~III-A]{YeAbbeRPA}. Related decoding methods use redundant code constraints~\cite{LianHagerPfister}, sparse projection families~\cite{FathollahiEtAlSparseRPA}, or pruned collapsed projection-aggregation~\cite{HuangZhangPrunedCPA}.

RPA analyses establish vanishing error probabilities for low-order Reed--Muller codes on the BSC and on general BMS channels~\cite{RameshwarLalithaRPA,FathollahiRameshwarLalithaRPA}.
For certain structured error patterns, suitable choices of directions
also reduce the number of projections needed for
correction~\cite{RathoreKashyapFewRPA}.
It is unclear if ideas from this work can be used to improve these.

The orbit construction above preserves the projected rate and the
error-bound exponent for the punctured-code decoder because it
preserves the maximum load. In standard RPA, each direction forms observations on all its cosets, so the projected word
uses the full received word. If we assign that full set of observations
to each direction, every coordinate has load one.
Thus, it is not clear how Finner's inequality might be applied to analyze RPA.

\section{Conclusion}

This paper applies Finner's inequality to analyze codes that can provide many correlated weak estimates of each bit via code projections.
For transitive codes with invariant projection families, the average projected rate controls how much information the projections supply, and the maximum coordinate load controls the exponent in the resulting error bound. For Reed--Muller codes these quantities yield vanishing block-error probability at rates approaching capacity.

For Reed--Muller codes, a single orbit of directions can substantially
reduce the number of projections while preserving the projected rate
and the maximum load, and hence the exponent in the block-error bound.
The same framework applies to other transitive codes with invariant
projection families. Appendix~\ref{sec:non-binary} extends it to
generalized Reed--Muller codes on channels with affine symmetry.
Finally, we mention some interesting open questions.
\begin{itemize}[leftmargin=*]
\item \textbf{Other channels.}
To what extent does this generalize to other channels?
Preliminary work indicates that the binary case extends to the symmetric capacity on asymmetric memoryless channels by adding an outer finite-field Brascamp-Lieb average over all codewords.
For non-binary channels, there are counterexamples that show additional conditions are required.
The reduction of finite-state channels to nearly memoryless block channels in~\cite{PfisterEtAlFSC} suggests a route to extending the present bounds to channels with memory.

\item \textbf{Other code families.} Are there other codes where puncturing can spread the load across coordinates while keeping the average projected rate close to the original rate?
The bounds presented here extend naturally to affine lifts of the kind introduced in~\cite{GuoKoppartySudanLift}, but whether the bounds lead to capacity results seems to depend on how the base code and lift parameters scale.

\item \textbf{Recursive projection-aggregation.}
Can this approach be extended to handle the projection step in RPA?
Can these ideas be used to meaningfully improve current analyses of RPA decoding?

\item \textbf{Classical-quantum channels.} On binary-input symmetric
classical-quantum channels, existing results give vanishing error for
individual bits and small sets of bits at rates a fixed amount below
the Holevo capacity~\cite{MandalPfisterCQ}. Can an overlap bound (e.g., the quantum Finner inequality) turn
that local reliability into a guarantee for the entire codeword?
Since observables on overlapping projections can fail to commute, this
extension would require a joint decoding measurement or a way to
control the disturbance caused by sequential measurements.
\end{itemize}

\section*{Acknowledgement}

The author would like to thank Galen Reeves for useful feedback on an earlier draft of this paper and interesting discussions on this topic.

\appendix
\section{An information-theoretic proof of Finner's inequality}
\label{app:finner}
This appendix proves Theorem~\ref{thm:finner} using only the chain rule
and convexity of relative entropy. The main step is an inequality
between relative entropies, which is a form of Shearer's inequality.
The notation is that of Section~\ref{sec:finner}: \(\mu\) is a product
distribution on \(\mathcal V=\prod_{j\in J}\mathcal V_j\), and the
weights \(w_B>0\), \(B\in\mathcal B\), satisfy
\eqref{eq:fractional-matching}. Identify \(J\) with \(\{1,\ldots,n\}\)
by numbering the coordinates in their given order.

\subsection{Shearer's inequality for relative entropy}
\label{sec:shearer}
Shearer's inequality bounds a joint entropy by the entropies of subsets
of the variables. In its usual form~\cite{ChungEtAl}, if every
coordinate of \(V=(V_1,\ldots,V_n)\) lies in at least \(k\) of the sets
\(B\) in a collection \(\mathcal B\), then
\[
 H(V)\le\frac1k\sum_{B\in\mathcal B}H(V_B).
\]
Han's inequality in Cover and Thomas~\cite{CoverThomas} is the case
where \(\mathcal B\) consists of all subsets of one fixed size. We need
a version that differs in three ways. The channel noise is a product
distribution that is usually not uniform, so entropy is replaced by
relative entropy with respect to a product reference. Channel outputs
may be continuous, and relative entropy avoids differential entropy.
Finally, the subsets are weighted to give a fractional matching where each element has coverage of at most one. The entropy form needs coverage of at least one, and the condition is reversed here because relative entropy enters with the opposite sign.

Let \(Q\) be a second joint mass function or density on \(\mathcal V\).
Its coordinates need not be independent. For \(B\subseteq J\), \(Q_B\)
is its marginal distribution on \(V_B\), obtained by summing or
integrating over the omitted coordinates.

\begin{theorem}[Relative-entropy Shearer]
\label{thm:shearer}
Under these definitions,
\begin{equation}
 D(Q\Vert\mu)\ge
       \sum_{B\in\mathcal B}w_BD(Q_B\Vert\mu_B).
 \label{eq:kl-shearer}
\end{equation}
\end{theorem}
\begin{proof}
The proof uses two standard facts about relative
entropy~\cite{CoverThomas}. The first is the chain rule with a product
reference,
\[
 D(q_{A,B}\Vert r_A r_B)
 =D(q_A\Vert r_A)
 +\E_{q_A}[D(q_{B\mid A}\Vert r_B)].
\]
The second is convexity in the first distribution: for
\(\theta_\ell\ge0\) with \(\sum_\ell\theta_\ell=1\),
\[
 D\!\left(\sum_\ell \theta_\ell p_\ell\middle\Vert r\right)
 \le\sum_\ell\theta_\ell D(p_\ell\Vert r).
\]
This follows from the log-sum inequality, and density versions use the same
pointwise inequality and integration.

We expand both sides of \eqref{eq:kl-shearer} by the chain rule and
compare term by term: conditioning on fewer coordinates can only
decrease divergence from a product reference.
Write \(V_{<j}=(V_1,\ldots,V_{j-1})\), and define the nonnegative number
\[
 d_j\coloneqq\E_{Q_{<j}}
 \left[D\bigl(Q_{V_j\mid V_{<j}}\Vert\mu_j\bigr)\right].
\]
The conditional divergence inside the brackets is a function of the
realized preceding coordinates. The divergence chain rule, with a
product reference, says
\[
 D(Q\Vert\mu)=\sum_{j=1}^n d_j.
\]
For \(j\in B\), write \(B_{<j}=B\cap\{1,\ldots,j-1\}\).
Applying the same chain rule to the marginal gives
\[
 D(Q_B\Vert\mu_B)=
 \sum_{j\in B}\E_{Q_{B_{<j}}}
 \left[D\bigl(Q_{V_j\mid V_{B_{<j}}}\Vert\mu_j\bigr)\right].
\]
Conditional on \(V_{B_{<j}}\), the distribution of \(V_j\) is a mixture of the
distributions conditional on the entire \(V_{<j}\). Convexity of
divergence in its first argument therefore gives
\[
 \E_{Q}\bigl[D\bigl(Q_{V_j\mid V_{B_{<j}}}\Vert\mu_j\bigr)\bigr]
 \le\E_{Q}\bigl[D\bigl(Q_{V_j\mid V_{<j}}\Vert\mu_j\bigr)\bigr]=d_j .
\]
Consequently
\begin{align*}
 \sum_B w_BD(Q_B\Vert\mu_B)
 &\le \sum_B w_B\sum_{j\in B}d_j\\
 &=\sum_j d_j\sum_{B\ni j}w_B\\
 &\le\sum_jd_j=D(Q\Vert\mu).
\end{align*}
The last inequality uses both \(d_j\ge0\) and
\eqref{eq:fractional-matching}. If \(D(Q\Vert\mu)=\infty\) there is
nothing to prove.
\end{proof}

\begin{remark}[Entropy form]
For finite discrete coordinate alphabets, choose the reference masses
strictly positive and expand the divergence:
\[
 D(Q_B\Vert\mu_B)
 =-H_Q(V_B)-\sum_{j\in B}
          \E_{Q_j}[\log_2\mu_j(V_j)].
\]
If every coordinate has total weight exactly one, the reference
terms cancel when summing, and \eqref{eq:kl-shearer} becomes
\[
 H_Q(V)\le\sum_Bw_BH_Q(V_B).
\]
This is the entropy form stated above, with \(w_B=1/k\). With loads
less than one, one can add singleton sets to fill the missing weights.
\end{remark}

\subsection{A change-of-distribution inequality}
Let \(r_U\) be a mass function or density, and let \(g\) be a bounded
real function, so that \(m_g\coloneqq\E_{r_U}[2^{g(U)}]\) is positive
and finite. Define the tilted distribution
\[
 r_{U,g}(u)\coloneqq\frac{r_U(u)2^{g(u)}}{m_g}.
\]
For any pmf or pdf \(q_U\) on the same alphabet, substitution into the
definition of divergence gives
\(D(q_U\Vert r_{U,g})=D(q_U\Vert r_U)-\E_{q_U}[g(U)]+\log_2 m_g\).
Nonnegativity of the left side proves
\begin{equation}
 D(q_U\Vert r_U)\ge
 \E_{q_U}[g(U)]
 -\log_2\E_{r_U}[2^{g(U)}],
 \label{eq:variational}
\end{equation}
with equality when \(q_U=r_{U,g}\).

\subsection{Proof of Theorem~\ref{thm:finner}}
First let \(f_B=2^{g_B}\) for bounded functions \(g_B\), and put
\(g(v)\coloneqq\sum_Bw_Bg_B(v_B)\). Let \(Q\) be \(\mu\) tilted by
\(g\), so that \eqref{eq:variational} holds with equality. Then
\begin{align}
 \log_2\E_{\mu}\bigl[2^{g(V)}\bigr]
 &=\E_{Q}[g(V)]-D(Q\Vert\mu)\nonumber\\
 &\le\sum_Bw_B\bigl\{
       \E_{Q_B}[g_B(V_B)]-D(Q_B\Vert\mu_B)\bigr\}\nonumber\\
 &\le\sum_Bw_B\log_2\E_{\mu_B}\bigl[2^{g_B(V_B)}\bigr].
 \label{eq:logpartition}
\end{align}
The first inequality is Theorem~\ref{thm:shearer}, and the second is
\eqref{eq:variational} applied to each \(B\). Exponentiating gives
\eqref{eq:finner} for bounded functions that are bounded away from
zero.

Next let the \(f_B\) be bounded and nonnegative. Apply the previous
case to \(f_B+\theta\) and let \(\theta\downarrow0\). The integrand on
the left of \eqref{eq:finner} is bounded and decreases to
\(\prod_Bf_B^{w_B}\), so its expectation converges, and the right side
is continuous in \(\theta\).

Finally let the \(f_B\) be nonnegative with finite expectations. Apply
the bounded case to \(\min(f_B,a)\) and let \(a\uparrow\infty\). Both
sides increase, and the monotone convergence theorem gives
\eqref{eq:finner}.\qed

\subsection{The converse and the entropy picture}
Theorem~\ref{thm:finner} was derived from Theorem~\ref{thm:shearer}.
The converse also holds, so the two inequalities are equivalent. We
show this for finite strictly positive mass functions. For a prescribed
\(Q\), choose \(g_B(v_B)\coloneqq\log_2(Q_B(v_B)/\mu_B(v_B))\). Each
expectation \(\E_{\mu_B}[2^{g_B(V_B)}]\) is one, so Finner's inequality
in the form \eqref{eq:logpartition} gives
\[
 \log_2\E_{\mu}\bigl[2^{\sum_Bw_Bg_B(V_B)}\bigr]\le0.
\]
Applying \eqref{eq:variational} to this sum gives
\[
 D(Q\Vert\mu)\ge
 \E_{Q}\left[\sum_Bw_Bg_B(V_B)\right]
 =\sum_Bw_BD(Q_B\Vert\mu_B),
\]
which is Theorem~\ref{thm:shearer}. Zero probabilities can be treated by
replacing distributions by positive mixtures and taking limits.
When \(D(Q\Vert\mu)<\infty\), restrict each alphabet to the support of \(\mu_j\), then replace \(Q\) by \((1-\epsilon)Q+\epsilon\mu\) and let \(\epsilon\downarrow0\). All divergences converge on these finite alphabets. For \(D(Q\Vert\mu)=\infty\), the claimed inequality is immediate.

\begin{remark}[The entropy picture]
Corollary~\ref{lem:event} also follows from
Theorem~\ref{thm:shearer} directly, and this derivation shows what the
weights are paying for. If \(\mu(F)>0\), let
\begin{equation}
 Q(v)\coloneqq\frac{\mu(v)\,\ind\{v\in F\}}{\mu(F)}
 \label{eq:conditioned-Q}
\end{equation}
be the distribution of \(V\) conditional on \(F\). The density ratio
\(Q/\mu\) equals \(1/\mu(F)\) on \(F\), so
\begin{equation}
 D(Q\Vert\mu)=\log_2\frac1{\mu(F)}.
 \label{eq:conditioning-cost}
\end{equation}
A rare event is expensive in relative entropy. Each marginal \(Q_B\) is
supported on \(A_B\), so \(D(Q_B\Vert\mu_B)\ge\log_2(1/p_B)\), and
Shearer's inequality adds these local costs with weights \(w_B\).
Conditioning creates dependence, but Shearer's inequality requires
independence only under the reference \(\mu\).
\end{remark}

\subsection{Historical notes}
Shearer's inequality originates in Chung, Graham, Frankl, and
Shearer~\cite{ChungEtAl}. Friedgut~\cite{Friedgut} explains how it
yields H\"older-type inequalities for products, including the
Loomis--Whitney inequality~\cite{LoomisWhitney}. Madiman and
Tetali~\cite{MadimanTetali} give generalizations, including an
inequality for relative entropies. An equal-weight version of
Theorem~\ref{thm:shearer} appears in Ganor, Kol, and
Raz~\cite[Lemma 8 and Appendix A]{GanorKolRaz}. The proof above also
covers arbitrary positive weights. The derivation of
Corollary~\ref{lem:event} in the remark above is similar to the proof
of the read-\(k\) tail bound of Gavinsky et al.~\cite{GavinskyEtAl}.

The equivalence between Theorems~\ref{thm:finner}
and~\ref{thm:shearer} is an instance of a general duality. A
Brascamp--Lieb inequality~\cite{BrascampLieb} bounds an integral of a
product of functions of coordinate projections, or more general linear
maps, by a product of separate norms or integrals, and
\eqref{eq:finner} is a coordinate-projection instance of that family.
The correspondence between entropy inequalities and Brascamp--Lieb
inequalities is developed in Carlen and
Cordero-Erausquin~\cite{CarlenCordero} and Liu et
al.~\cite{LiuEtAl}.

\section{A binomial point-mass bound}
\label{app:elementary}

For a sum of \(n\) independent fair bits, consecutive masses have
ratio \((n-j)/(j+1)\), so the maximum is attained at a middle integer.
For \(n=2a\) the central mass is
\(c_a\coloneqq2^{-2a}\binom{2a}{a}\), and we claim
\[
 c_a\le\frac1{\sqrt{3a+1}}.
\]
This holds at \(a=0\). Since \(c_a=c_{a-1}(2a-1)/(2a)\), the induction
step is the inequality
\[
 \left(\frac{2a-1}{2a}\right)^2\le\frac{3a-2}{3a+1},
\]
which after clearing denominators reads \(1-a\le0\).
For \(n=2a+1\), the central mass equals \(c_{a+1}\).
For \(n\ge0\) the maximum point mass is at most \(\sqrt{2/(3n+2)}\), which is at most \(\sqrt{2/(3n)}\) for \(n\ge1\).

\section{Nonbinary codes and channels}
\label{sec:non-binary}

\subsection{Fields, rates, and information units}
Let \(q\) be a fixed prime power and \(\F_q\) the field with \(q\)
elements. We use a linear code \(\cC\le\F_q^J\) of dimension \(K\),
where \(J\) is the totally ordered coordinate set and \(N=|J|\).
The code has \(q^K\) words and symbol rate \(R=K/N\). As in the binary
case, we assume that the transmitted codeword \(X\) is uniform and that
no coordinate is constant. The map from a codeword to any one of its
coordinates is then a nonzero linear map onto \(\F_q\), so each \(X_i\)
is uniform on \(\F_q\).

To compare information and capacity with the symbol rate, we use
\[
 H_q(U)\coloneqq\frac{H(U)}{\log_2q},\quad
 I_q(U;V)\coloneqq\frac{I(U;V)}{\log_2q},\quad
 C_q(W)\coloneqq\frac{C(W)}{\log_2q},
\]
and normalize conditional entropy in the same way. A uniform field
symbol thus has entropy one. Relative entropy \(D\) is still measured
in bits.

For a projection \(S\subseteq J\) and target \(i\in S\), write
\[
 I_{q,i}(S)\coloneqq I_q(X_i;Y_{S\setminus\{i\}}).
\]
The projection distributions \(\alpha\) and \(\alpha_i\), the average
projected rate \(R'\), and the maximum load \(\rho\) are defined as
before. If the code is transitive, \(\alpha\) is invariant under the
transitive group, and a uniform input achieves channel capacity, the
initial bound of Section~\ref{sec:seed} gives
\begin{equation}
 \E_{\alpha_i}[I_{q,i}(S)]\ge C_q(W)-R'.
 \label{eq:q-seed}
\end{equation}
Indeed, \(H(X_S)=K_S\log_2q\), so dividing the chain-rule calculation
by \(\log_2q\) gives the projected rate \(K_S/|S|\) in the same units
as \(C_q(W)\). The averaging argument over projections and targets
then applies as before.

We denote by \(P_s(i)\) the extrinsic symbol-error probability of the
MAP decoder, which estimates \(X_i\) from \(Y_{J\setminus\{i\}}\) and
chooses uniformly among symbols tied for the largest posterior
probability.

\subsection{The erasure channel}
The \(q\)-ary erasure channel outputs the transmitted field symbol
with probability \(1-\varepsilon\), and \(?\) with probability
\(\varepsilon\). Its normalized capacity is \(1-\varepsilon\).
Given the observed symbols, the compatible codewords form an
affine solution space over \(\F_q\). The image of its underlying
linear subspace at one coordinate is either \(\{0\}\) or \(\F_q\),
since a subspace of the one-dimensional space \(\F_q\) has dimension
zero or one. The posterior target is consequently either known or
uniform on all \(q\) symbols. Its normalized entropy is again exactly
the indicator of ambiguity.

Assume the projection distribution \(\alpha\) is invariant under a transitive coordinate automorphism group and \(R'\le R+\delta\) for some \(\delta\ge0\). Write \(P_e(i)\) for the probability that the posterior on \(X_i\) is uniform on all \(q\) symbols.
The erasure-pattern space, product distribution, containment of
failure events, and proof of Theorem~\ref{thm:bec} apply without
change.
With
\(\Delta=1-\varepsilon-R-\delta>0\),
\[
 P_e(i)\le(1-\Delta)^{1/\rho}
                         \le e^{-\Delta/\rho}.
\]
Uniform random tie breaking among the \(q\) possible symbols gives
symbol error \(P_s(i)=(1-1/q)P_e(i)\).
Linearity over the field is used here: a more general additive-group
code could leave ambiguity on a proper subgroup instead.

\subsection{Hypothesis testing}
Let \(\mathcal Y'\) be the observation space. To decide which value a
symbol \(U\in\F_q\) takes, we observe \(Y'\in\mathcal Y'\). For
\(a\in\F_q\), let \(q_a\) be the conditional mass function or density
of \(Y'\) given \(U=a\). For brevity, we write expressions involving
the observation using integrals. For discrete observations, each
integral is replaced by a sum over the possible values of \(Y'\).

\begin{definition}[\(q\)-ary hypothesis testing]
\label{def:qary-test}
For distinct \(a,b\in\F_q\), the pairwise log-likelihood ratio and
Bhattacharyya parameter are
\[
 \Lambda^{a,b}(y')\coloneqq\log_2\frac{q_a(y')}{q_b(y')},\qquad
 Z^{a,b}\coloneqq\int_{\mathcal Y'}\sqrt{q_a(y')q_b(y')}\,dy'.
\]
The LLR is positive when the observation favors \(a\) over \(b\).
It takes extended-real values when exactly one of the two likelihoods
vanishes and may be assigned arbitrarily where both vanish.

When the hypotheses are equally likely, the unconditional observation
law is \(\bar q\coloneqq q^{-1}\sum_{a\in\F_q}q_a\). By Bayes' rule,
the posterior probability of hypothesis \(a\) is
\[
 \Phi_a(y')\coloneqq\Prb\{U=a\mid Y'=y'\}
 =\frac{q_a(y')}{q\,\bar q(y')}
 \qquad\text{where }\bar q(y')>0.
\]
The posterior vector \(\boldsymbol{\Phi}(y')=(\Phi_a(y'))_{a\in\F_q}\)
may be chosen arbitrarily as a probability vector wherever
\(\bar q(y')=0\).
\end{definition}

For \(q=2\), the quantities \(\Lambda^{0,1}\), \(Z^{0,1}\), and
\(\Phi_1\) are exactly \(\Lambda\), \(Z\), and \(\Phi\) from
Section~\ref{sec:bms}.

The decoder compares the transmitted symbol with each alternative.
For a comparison between \(a\) and \(b\), the pairwise Bhattacharyya
parameter gives an exponential moment of the LLR under hypothesis
\(a\).

\begin{lemma}[Pairwise Bhattacharyya parameter]
\label{lem:qary-moment}
For distinct \(a,b\in\F_q\), define
\[
 f^{a,b}(y')\coloneqq
 \begin{cases}
  2^{-\Lambda^{a,b}(y')/2},&q_a(y')>0,\\
  0,&q_a(y')=0.
 \end{cases}
\]
Then \(\E_{q_a}[f^{a,b}(Y')]=Z^{a,b}\).
\end{lemma}
\begin{proof}
Apply Lemma~\ref{lem:bhattacharyya-moment} to the two conditional laws
\(q_a\) and \(q_b\), with \(a\) in the role of hypothesis zero. On the
support of \(q_a\), the product \(q_af^{a,b}\) equals
\(\sqrt{q_aq_b}\), and both expressions vanish elsewhere. Integrating
gives the identity.
\end{proof}

Under hypothesis \(a\), the event that the likelihood of \(b\) is at
least that of \(a\) is the event \(\Lambda^{a,b}(Y')\le0\), on which
\(f^{a,b}(Y')\ge1\). The same comparison will apply to the weighted
sum of LLRs when we combine projections.

The initial bound controls the information that an observation
provides about the entire symbol. The connection to the pairwise
comparisons comes from averaging their Bhattacharyya parameters.

\begin{lemma}[Average Bhattacharyya parameter and information]
\label{lem:qary-average}
If \(U\) is uniform on \(\F_q\), then
\[
 1-\overline Z\ge c_q I_q(U;Y'),\qquad
 \overline Z\coloneqq\frac{1}{q(q-1)}\sum_{a\ne b}Z^{a,b},\qquad
 c_q\coloneqq\frac{\ln q}{4(q-1)},
\]
where the sum runs over ordered pairs of distinct symbols.
\end{lemma}
\begin{proof}
Let \(u\) be the uniform probability vector on \(\F_q\). For a
probability vector \(\phi\) on \(\F_q\), set
\[
 A(\phi)\coloneqq\sum_a\sqrt{\phi_a u_a},\qquad
 z(\phi)\coloneqq\frac{(\sum_a\sqrt{\phi_a})^2-1}{q-1}.
\]
Expanding the square expresses \(z(\phi)\) as the sum of
\(\sqrt{\phi_a\phi_b}\) over \(a\ne b\), divided by \(q-1\). For the
posterior vector \(\boldsymbol{\Phi}(y')\), multiplying each such term
by \(\bar q(y')\) gives \(\sqrt{q_a(y')q_b(y')}/q\). Thus
\[
 \E_{\bar q}[z(\boldsymbol{\Phi}(Y'))]=\overline Z.
\]
Since \(u_a=1/q\), the two functions satisfy
\(1-z(\phi)=\frac{q}{q-1}(1-A(\phi)^2)\).

Using \(\ln t\le t-1\) in the relative entropy gives
\[
 D(\phi\Vert u)
 \le\frac{q}{\ln2}\sum_a(\phi_a-u_a)^2
 \le\frac{q}{\ln2}\left(\sum_a|\phi_a-u_a|\right)^2.
\]
Factor each difference as
\[
 |\phi_a-u_a|=|\sqrt{\phi_a}-\sqrt{u_a}|(\sqrt{\phi_a}+\sqrt{u_a}).
\]
By Cauchy--Schwarz, the squared sum is at most
\((2-2A(\phi))(2+2A(\phi))=4(1-A(\phi)^2)\). Hence
\[
 D(\phi\Vert u)\le\frac{4(q-1)}{\ln2}(1-z(\phi)).
\]
The expected relative entropy of the posterior from the uniform prior
is \(I(U;Y')=\log_2q\,I_q(U;Y')\). Taking expectations and using the
identity for \(\overline Z\) gives the result.
\end{proof}

This lemma applies to any observation of a uniform symbol. For the
projected tests below, affine symmetry will make all the pairwise
coefficients equal, so the bound on their average will apply to each
alternative in the decoder.

\subsection{Local output distribution}
For a projection \(S\subseteq J\) and target \(i\in S\), set
\(\mathcal Y'=\mathcal Y^{|S|-1}\), with coordinates in the order
inherited from \(J\). The extrinsic decoder tests the \(q\) possible
values of \(X_i\) using the observation
\(Y'=Y_{S\setminus\{i\}}\in\mathcal Y'\).

Since \(X_S\) is uniform on \(\cC|_S\), conditioning on \(X_i=a\)
makes \(X_S\) uniform on
\[
 \mathcal D_{S,a}\coloneqq\{c'\in\cC|_S:c'_i=a\},\qquad a\in\F_q.
\]
The code is linear and the target coordinate is not constant, so these
sets are cosets of the same subspace and each contains \(q^{K_S-1}\)
words. For \(y'=(y_j)_{j\in S\setminus\{i\}}\in\mathcal Y'\), averaging
the memoryless channel law over the coset gives
\begin{equation}
 q_a(y')=p_{Y_{S\setminus\{i\}}\mid X_i}(y'\mid a)
 =q^{-(K_S-1)}\sum_{c'\in\mathcal D_{S,a}}
    \prod_{j\in S\setminus\{i\}}W(y_j\mid c'_j).
 \label{eq:qary-local-mixtures}
\end{equation}

We apply Definition~\ref{def:qary-test} to these conditional laws.
The subscript \(S,i\) records the projection and target in the
pairwise LLR \(\Lambda_{S,i}^{a,b}\) and Bhattacharyya parameter
\(Z_{S,i}^{a,b}\). The posterior probabilities
\[
 \Phi_{i,a}^S(y')\coloneqq\Prb\{X_i=a\mid Y_{S\setminus\{i\}}=y'\},
 \qquad a\in\F_q,
\]
form the extrinsic estimate of \(X_i\) from \(S\). In particular, the
pairwise LLR is the log ratio of the posterior probabilities of \(a\)
and \(b\) wherever at least one is positive.

Under the conditional law \(q_a\), Lemma~\ref{lem:qary-moment} gives
the exponential moment
\[
 \E_{q_a}[2^{-\Lambda_{S,i}^{a,b}(Y')/2}]=Z_{S,i}^{a,b}.
\]
The law \(q_a\) is a mixture over projected codewords, so the observed
coordinates can be dependent. To apply Finner's inequality, we next
use symmetry to evaluate the moments for comparisons between \(0\) and
each alternative under the product law obtained by transmitting the
all-zero codeword.

\subsection{Additive symmetry and the all-zero codeword}

\begin{definition}[Additive channel symmetry]
\label{def:qary-additive}
A channel with input alphabet \(\F_q\) has \emph{additive symmetry}
if, for each \(d\in\F_q\), there is an invertible output relabeling
\(\tau_d\) that sends the output law for input \(x\) to the output law
for input \(x+d\), for every \(x\in\F_q\). For continuous outputs, we
use volume-preserving relabelings.
\end{definition}

Averaging any input distribution over all translations makes it
uniform. Each translation preserves mutual information because it can
be matched by an output relabeling. Concavity in the input
distribution therefore shows that uniform input achieves capacity.

The all-zero reference distribution from Definition~\ref{def:allzero}
applies here as well. For target \(i\), it is the product law
\[
 \mu^{(i)}(y_{J\setminus\{i\}})=\prod_{j\in J\setminus\{i\}}W(y_j\mid0).
\]
Its marginal on \(S\setminus\{i\}\) is denoted by
\(\mu^{(i)}_{S\setminus\{i\}}\). For a projected codeword
\(c'\in\cC|_S\), write
\(\tau_{c'}(y')=(\tau_{c'_j}(y_j))_{j\in S\setminus\{i\}}\).
By memorylessness, this relabeling sends the all-zero marginal to the
output law for \(c'\) on the observed coordinates.

\begin{lemma}[All-zero codeword for a channel with additive symmetry]
\label{lem:qary-allzero}
Let \(\cC\) be a field-linear code used on a channel with additive
symmetry. Fix a projection \(S\subseteq J\) and target \(i\in S\)
whose coordinate is not constant, and let \(q_a\) be the conditional
law in \eqref{eq:qary-local-mixtures} for this projected test.
\begin{enumerate}[label=\textup{(\alph*)},leftmargin=*]
 \item For every \(c'\in\cC|_S\) and \(a\in\F_q\),
 \[
  q_{a+c'_i}(\tau_{c'}(y'))=q_a(y').
 \]
 In particular, a codeword with target zero preserves every likelihood.
 \item For every \(a\ne0\), with \(Y'=Y_{S\setminus\{i\}}\),
 \begin{equation}
  \E_{\mu^{(i)}_{S\setminus\{i\}}}[2^{-\Lambda_{S,i}^{0,a}(Y')/2}]
  =Z_{S,i}^{0,a}.
  \label{eq:qary-moment-identity}
 \end{equation}
\end{enumerate}
\end{lemma}
\begin{proof}
Adding \(c'\) maps \(\mathcal D_{S,a}\) bijectively onto
\(\mathcal D_{S,a+c'_i}\). Applying the channel relabeling at each
observed coordinate carries each term of the first mixture to its
corresponding term in the second, giving the likelihood identity.

Every component of \(q_0\) is the output law of a projected codeword
with target zero. The corresponding relabeling preserves both
likelihoods \(q_0\) and \(q_a\), so the exponential moment is the same
in every component. Its value in the mixture \(q_0\) is
\(Z_{S,i}^{0,a}\) by Lemma~\ref{lem:qary-moment}, and one component is
the all-zero marginal. The all-zero component has positive weight in
\(q_0\), so \(q_0(Y')>0\) almost surely under that marginal.
\end{proof}

\subsection{The pairwise product bound}

\begin{lemma}[Product bound for a fixed target]
\label{lem:qary-product}
Let \(\cC\) be a field-linear code used on a channel with additive
symmetry, and fix a target \(i\) whose coordinate is not constant.
If the positive weights \(w_i(S)\) form a fractional matching on the
output sets \(S\setminus\{i\}\), then
\begin{equation}
 P_s(i)
 \le\sum_{a\in\F_q\setminus\{0\}}\prod_S (Z_{S,i}^{0,a})^{w_i(S)}.
 \label{eq:q-pair}
\end{equation}
All sums and products over \(S\) run over the positive-weight
projections through \(i\).
\end{lemma}
\begin{proof}
The decoder scores each candidate \(a\in\F_q\) by combining the log
posterior probabilities from the projections,
\[
 L_i(a;y)\coloneqq\sum_S w_i(S)\log_2\Phi_{i,a}^S(y_{S\setminus\{i\}}),
 \qquad y\in\mathcal Y^{J\setminus\{i\}}.
\]
It chooses a symbol with the largest score, breaking ties uniformly.
For each transmitted word \(c\), the coordinatewise relabeling
\(\tau_c\) sends the all-zero output law to the output law for \(c\).
By Lemma~\ref{lem:qary-allzero}(a), it shifts the symbol labels of the
posterior probabilities, and hence of the scores, by \(c_i\). The
probability of error is therefore the same for every transmitted word,
including the contribution from ties.

Under all-zero transmission, the posterior probability of zero is
positive almost surely in every projection. For each alternative
\(a\ne0\), the score for zero minus the score for \(a\) is thus well
defined and equals
\[
 T_{i,a}(y)\coloneqq\sum_S w_i(S)\Lambda_{S,i}^{0,a}(y_{S\setminus\{i\}}).
\]
A wrong decision requires \(T_{i,a}\le0\) for at least one
alternative. For that comparison, define
\[
 f_{S,i}^{0,a}(y')\coloneqq
 \begin{cases}
  2^{-\Lambda_{S,i}^{0,a}(y')/2},&q_0(y')>0,\\
  0,&q_0(y')=0,
 \end{cases}
 \qquad y'\in\mathcal Y^{|S|-1},
\]
where \(q_0\) is the conditional law in \eqref{eq:qary-local-mixtures}
for projection \(S\) and target \(i\).

Under the all-zero reference law, \(2^{-T_{i,a}/2}\) is almost surely
the product of the \(f_{S,i}^{0,a}\) raised to their respective
weights. Markov's inequality, Finner's inequality, and
Lemma~\ref{lem:qary-allzero}(b) give
\begin{align*}
 \mu^{(i)}\{T_{i,a}\le0\}
 &\le \E_{\mu^{(i)}}[2^{-T_{i,a}/2}]\\
 &\le \prod_S\left(\E_{\mu^{(i)}_{S\setminus\{i\}}}
    [f_{S,i}^{0,a}(Y_{S\setminus\{i\}})]\right)^{w_i(S)}
 =\prod_S(Z_{S,i}^{0,a})^{w_i(S)}.
\end{align*}
Taking the union bound over \(a\ne0\) bounds the error of the score
decoder. The extrinsic symbol-MAP decoder minimizes this error
probability, so the same bound holds for \(P_s(i)\).
\end{proof}

\subsection{Affine symmetry and the fixed-symbol bound}

\begin{definition}[Affine channel symmetry]
\label{def:qary-affine}
A channel with input alphabet \(\F_q\) has \emph{affine symmetry} if
every input permutation \(x\mapsto\gamma x+d\), with
\(\gamma\in\F_q^\times\) and \(d\in\F_q\), is realized by an invertible
output relabeling. For continuous outputs, we use volume-preserving
relabelings as in Definition~\ref{def:qary-additive}.
\end{definition}

The \(q\)-ary symmetric channel and the \(q\)-ary erasure channel have
affine symmetry.

\begin{lemma}[Equality of pairwise Bhattacharyya parameters]
\label{lem:qary-affine}
For a field-linear code used on a channel with affine symmetry, fix a
projection \(S\subseteq J\) and a target \(i\in S\) whose coordinate is
not constant. Then \(Z_{S,i}^{a,b}\) has a common value \(Z_{S,i}\) for
all distinct \(a,b\in\F_q\).
\end{lemma}
\begin{proof}
For two ordered pairs \((a,b)\) and \((\tilde a,\tilde b)\) of distinct
symbols, choose \(\gamma=(\tilde b-\tilde a)/(b-a)\) and
\(d=\tilde a-\gamma a\). The target map \(x\mapsto\gamma x+d\) then
sends \(a\) to \(\tilde a\) and \(b\) to \(\tilde b\). Choose a
projected codeword \(c'\) with \(c'_i=d\). The map
\(x_S\mapsto\gamma x_S+c'\) preserves the projected code and carries
each target coset to the coset with the transformed target value.
Applying the channel relabeling for \(x\mapsto\gamma x+c'_j\) at each
observed coordinate therefore carries both conditional laws to those
for \(\tilde a,\tilde b\). Relabeling the observation in the
Bhattacharyya integral gives \(Z_{S,i}^{a,b}=Z_{S,i}^{\tilde a,\tilde b}\).
\end{proof}

The common value \(Z_{S,i}\) is also the average pairwise coefficient.
Lemma~\ref{lem:qary-average} applied to \(U=X_i\) and
\(Y'=Y_{S\setminus\{i\}}\) therefore gives
\begin{equation}
 1-Z_{S,i}\ge c_q I_{q,i}(S).
 \label{eq:q-entropy}
\end{equation}

\begin{theorem}[Fixed-symbol bound]
\label{thm:qary}
Let \(\cC\) be a field-linear code with no constant coordinates and a
transitive group \(G\) of coordinate automorphisms. Let \(\alpha\) be a
\(G\)-invariant distribution on \(M\)-element projections, with
\(M\ge2\) and maximum load \(\rho\). Suppose \(W\) has affine symmetry,
\(R'\le R+\delta\), and \(\Delta=C_q(W)-R-\delta>0\). Then every target
\(i\) satisfies
\[
 P_s(i)\le(q-1)\exp(-c_q\Delta/\rho).
\]
\end{theorem}
\begin{proof}
By Lemma~\ref{lem:weights}, the weights \(w_i(S)=\alpha_i(S)/\rho\)
form a fractional matching on the output sets \(S\setminus\{i\}\).
By Lemma~\ref{lem:qary-affine}, all \(q-1\) alternatives in
Lemma~\ref{lem:qary-product} have the same product bound. Since
\(Z_{S,i}\le\exp[-(1-Z_{S,i})]\), we obtain
\begin{align*}
 P_s(i)&\le(q-1)\prod_{S:\,\alpha_i(S)>0} Z_{S,i}^{w_i(S)}\\
 &\le(q-1)\exp\left(-\frac{c_q}{\rho}\E_{\alpha_i}[I_{q,i}(S)]\right)\\
 &\le(q-1)\exp(-c_q\Delta/\rho).
\end{align*}
The second line uses \eqref{eq:q-entropy}, and the last line uses the
initial bound \eqref{eq:q-seed}, which gives
\(\E_{\alpha_i}[I_{q,i}(S)]\ge C_q(W)-R'\ge\Delta\).
\end{proof}

Decoding each coordinate by its extrinsic symbol-MAP rule and taking
a union bound gives
\begin{equation}
 P_{\mathrm{block}}\le N(q-1)\exp(-c_q\Delta/\rho).
 \label{eq:q-main}
\end{equation}
The same bound holds under optimal block decoding.

\subsection{Additive symmetry and indistinguishable symbols}
The pairwise bound \eqref{eq:q-pair} holds for channels with additive
symmetry.

\begin{example}[Additive symmetry and indistinguishable symbols]
\label{ex:qary-indistinguishable}
Write each element of \(\F_4\) as \(a+b\omega\), where
\(a,b\in\F_2\) and \(\omega^2=1+\omega\). Consider the deterministic
channel that outputs \(a\). Translating the input by
\(d_0+d_1\omega\) adds \(d_0\) to the output, so the channel has
additive symmetry.

For a uniform input, the output reveals one of the two input bits,
giving normalized mutual information \(1/2\). The inputs \(0\) and
\(\omega\) both give output zero, so \(Z^{0,\omega}=1\). Multiplication
by \(\omega\) sends this pair to \(0\) and \(1+\omega\), which give
different outputs. No output relabeling can realize that multiplication.
Thus even with additive symmetry, positive information about the symbol
can coexist with a pair of hypotheses that the channel cannot distinguish.
\end{example}

\begin{remark}[Randomized symmetrization]
\label{rem:qary-symmetrization}
Given a channel \(W\) with input alphabet \(\F_q\), choose an affine
permutation \(T\) uniformly and independently at each use. For input
\(x\), send \(T(x)\) through \(W\) and reveal \(T\) along with the
channel output \(V\). The new channel has output \((T,V)\). For any
affine input permutation \(h\), the output relabeling
\[
 (t,v)\longmapsto(t\circ h^{-1},v)
\]
realizes \(x\mapsto h(x)\), since \((t\circ h^{-1})(h(x))=t(x)\).
The new channel therefore has affine symmetry.

For a uniform input, revealing \(T\) conveys no information about
that input by itself. Conditional on each revealed permutation, the
input to \(W\) is uniform, and the receiver can invert the permutation.
The new channel's uniform-input information is therefore the
uniform-input information of \(W\).
For each \(t\), the bijection \(x\mapsto t(x)\) gives \(I(X;V\mid T=t)=I(t(X);V\mid T=t)\). For uniform \(X\), the right-hand side is the uniform-input information of \(W\). Affine symmetry makes this quantity the capacity of the new channel.
\end{remark}

\subsection{Generalized Reed--Muller codes}

\begin{definition}[Generalized Reed--Muller code]
\label{def:grm}
The code \(\mathrm{GRM}_q(r,m)\) evaluates polynomials of total degree
at most \(r\) at the points of \(J=\F_q^m\). Choose a total order on
\(\F_q\) and give \(J\) the induced lexicographic order. The relation
\(x_k^q=x_k\) at every evaluation point allows us to reduce each
individual exponent to \(\{0,\ldots,q-1\}\) without increasing total
degree.
\end{definition}

A linear combination of the reduced monomial evaluation vectors is
zero precisely when the corresponding polynomial vanishes at every
point of \(\F_q^m\). To see that all its coefficients must then
vanish, write it as
\[
 \sum_{e=0}^{q-1}x_m^e f_e(x_1,\ldots,x_{m-1}).
\]
For every fixed choice of \(x_1,\ldots,x_{m-1}\), this polynomial in
\(x_m\) has degree at most \(q-1\) and vanishes at all \(q\) field
elements. Hence every \(f_e\) vanishes on \(\F_q^{m-1}\), and induction
gives the claim. The allowed monomials therefore form a basis. If
\(U_1,\ldots,U_m\) are independent and uniform on
\(\{0,\ldots,q-1\}\), the fraction of exponent vectors with total
degree at most \(r\) is
\begin{equation}
 R_q(r,m)=\Prb\left\{\sum_{k=1}^mU_k\le r\right\}.
 \label{eq:grm-rate}
\end{equation}

As in the binary case, invertible affine maps on \(\F_q^m\) are code
automorphisms. Affine substitution and the subsequent reduction of
powers do not increase total degree. These maps act doubly
transitively on \(J\), since a translation can send the first point
of an ordered pair to zero and an invertible linear map can send the
resulting nonzero difference to any other.

Take \(\alpha\) uniform on the affine \((m-t)\)-flats. An affine
coordinate change carries each such flat \(S\) to the subspace where
the last \(t\) coordinates are zero. Restricting a polynomial to that
subspace leaves a polynomial of degree at most \(r\) in \(m-t\)
variables, and every such polynomial extends by ignoring the last
\(t\) variables. Thus, in the flat's affine coordinates, the projected
code is \(\mathrm{GRM}_q(r,m-t)\). In particular,
\[
 N=q^m,\qquad M=q^{m-t},\qquad R'=R_q(r,m-t).
\]
By double transitivity, Lemma~\ref{lem:loads}(c) gives the exact
maximum load
\[
 \rho=\frac{q^{m-t}-1}{q^m-1},\qquad \rho^{-1}\ge q^t.
\]
The remaining ingredient for the block-error bound is an estimate of
how much the projected rate \(R_q(r,m-t)\) can exceed \(R_q(r,m)\).

The next lemma replaces the binomial estimate behind
\eqref{eq:rm-inflation}.
For a bound that is independent of $q$, see~\cite[Lemma~11]{ReevesPfisterGRM}.

\begin{lemma}[Rate increase for generalized Reed--Muller codes]
\label{lem:grm-rate}
For integers \(r\ge0\) and \(0\le t<m\),
\begin{equation}
 0\le R_q(r,m-t)-R_q(r,m)
 \le(q-1)\,t\sqrt{\frac{3}{2(m-t)}}.
 \label{eq:grm-inflation}
\end{equation}
\end{lemma}
\begin{proof}
Set \(n=m-t\), \(U'=\sum_{k=1}^{n}U_k\), and
\(U''=\sum_{k=n+1}^{m}U_k\), with the independent uniform variables
from \eqref{eq:grm-rate}. Since \(0\le U''\le(q-1)t\),
\[
 R_q(r,n)-R_q(r,m)=\Prb\{U'\le r<U'+U''\}
 \le\Prb\{r-(q-1)t<U'\le r\}.
\]
The last event contains at most \((q-1)t\) integer values of \(U'\).
It remains to bound the probability of any one value.

Group the possible values of each \(U_k\) into adjacent pairs
\(\{0,1\},\{2,3\},\ldots\), leaving \(q-1\) as a singleton when \(q\) is
odd. Write \(U_k=2P_k+B_k\), where \(P_k=\lfloor U_k/2\rfloor\)
identifies the pair or singleton. Conditional on \(P_1,\ldots,P_n\), the
\(B_k\) are independent. Each pair contributes a fair bit and the
singleton contributes zero.

Let \(A\) count the indices that fall in pairs. Then \(A\) is binomial
with \(n\) trials and success probability
\(\theta=2\lfloor q/2\rfloor/q\ge2/3\). Given \(P_1,\ldots,P_n\), the sum
\(U'\) is a constant plus a sum of \(A\) fair bits. The binomial
point-mass bound in Appendix~\ref{app:elementary} is
\(\sqrt{2/(3A+2)}\le1/\sqrt{A+1}\). Averaging over the conditioning and
applying Cauchy--Schwarz gives, for every integer \(s\),
\[
 \Prb\{U'=s\}
 \le \E\left[\frac1{\sqrt{A+1}}\right]
 \le \left(\E\left[\frac1{A+1}\right]\right)^{1/2}.
\]
Using \(\binom na/(a+1)=\binom{n+1}{a+1}/(n+1)\) in the binomial sum
gives
\[
 \E\left[\frac1{A+1}\right]
 =\frac{1-(1-\theta)^{n+1}}{(n+1)\theta}
 \le\frac1{(n+1)\theta}.
\]
Thus every point probability is at most \(\sqrt{3/(2n)}\).
Multiplying by the number of integers in the interval and substituting
\(n=m-t\) proves the bound.
\end{proof}

The lemma holds for every order \(r\), so no restriction on the
parameter range is needed. The constant is not optimized. It does not
capture the decay of the point probabilities with \(q\), which is
harmless because \(q\) is fixed.

\begin{theorem}[Generalized Reed--Muller codes achieve capacity]
\label{thm:grm}
Fix \(q\), a channel \(W\) with affine symmetry, and
\(\delta\in(0,1/2]\). For any order \(r_m\) with
\(R_m\coloneqq R_q(r_m,m)\le C_q(W)-2\delta\), the optimal block-error
probability of \(\mathrm{GRM}_q(r_m,m)\) on \(W\) satisfies
\[
 P_{\mathrm{block}}
 \le(q-1)\exp\left(m\ln q
      -c_q\delta\,q^{\delta\sqrt m/(2(q-1))-1}\right).
\]
For fixed \(q\) and \(\delta\), this bound tends to zero as
\(m\to\infty\).
\end{theorem}
\begin{proof}
Choose
\[
 t=\left\lfloor\frac{\delta\sqrt m}{2(q-1)}\right\rfloor
\]
and take \(\alpha\) uniform on the affine \((m-t)\)-flats. This
distribution is invariant under the affine automorphism group. When
\(t=0\), the only projection is \(J\). Since
\(0\le t\le\sqrt m/4\le m/4\), each projection has at least \(q\)
points. Lemma~\ref{lem:grm-rate} gives
\[
 R'-R_m\le(q-1)t\sqrt{\frac{3}{2(m-t)}}
 \le\frac{\delta}{2}\sqrt{\frac{3m}{2(m-t)}}
 \le\frac{\delta}{\sqrt2}\le\delta.
\]
Thus \(\delta\) is a valid rate allowance, and the remaining gap is
\(\Delta=C_q(W)-R_m-\delta\ge\delta\).

The load formula gives
\(\rho^{-1}\ge q^t\ge q^{\delta\sqrt m/(2(q-1))-1}\). Substituting this
and \(N=q^m\) into the block-error bound \eqref{eq:q-main} proves the
claim. The term subtracted in the exponent grows exponentially in
\(\sqrt m\), so it eventually dominates \(m\ln q\).
\end{proof}

For any desired rate \(0<R<C_q(W)\), choose the largest order whose
rate is at most \(R\), for all sufficiently large \(m\). Adjacent rates
differ by a single point probability, bounded by \(\sqrt{3/(2m)}\) in
the proof of Lemma~\ref{lem:grm-rate}. The chosen rates therefore tend
to \(R\), and the theorem applies with any fixed
\(0<2\delta<C_q(W)-R\).

\end{document}